\documentclass[11pt,draftclsnofoot,onecolumn,journal,letterpaper]{IEEEtran}
\usepackage[T1]{fontenc}
\usepackage{cite}
\usepackage{amsmath,mathtools}
\usepackage{newtxtext}
\usepackage{newtxmath}
\usepackage{graphicx}
\usepackage{tikz}
\usetikzlibrary{arrows.meta}
\usepackage{microtype}
\usepackage[hidelinks,pdfencoding=auto]{hyperref}
\newcommand{\PaperTitle}{A Single-Letter Characterization of the\TitleBreak Broadcast Channel Capacity Region}
\newcommand{\TitleBreak}{\texorpdfstring{\\}{\space}}
\hypersetup{pdftitle={\PaperTitle},pdfauthor={Farzin Salek and Graeme Smith}}
\renewenvironment{abstract}
  {\par\small\noindent\textbf{\textit{\abstractname}---}\ignorespaces}
  {\par\medskip}
\renewenvironment{IEEEkeywords}
  {\par\small\noindent\textbf{\textit{\IEEEkeywordsname}---}\ignorespaces}
  {\par\smallskip}
\newtheorem{theorem}{Theorem}
\newtheorem{lemma}{Lemma}
\newtheorem{prop}{Proposition}
\newtheorem{cor}{Corollary}
\newcommand{\C}{\mathcal C}
\newcommand{\E}{\mathbb E}
\newcommand{\X}{\mathcal X}
\newcommand{\Sset}{\mathcal S}
\newcommand{\deq}{\mathrel{\stackrel{\mathrm d}{=}}}
\newcommand{\ind}{\mathrel{\perp\!\!\!\perp}}
\newcommand{\cl}{\operatorname{cl}}
\newcommand{\hbin}{h_2}
\newcommand{\one}{\mathbf 1}
\newcommand{\supp}{\operatorname{supp}}
\begin{document}
\title{\PaperTitle}
\author{Farzin~Salek\textsuperscript{1,2,3}\qquad Graeme~Smith\textsuperscript{1,4}%
\thanks{F.~Salek acknowledges support from the European Commission through
a Marie Sk\l{}odowska-Curie Global Fellowship. G.~Smith acknowledges
support from the NSERC--NSF Alliance program under Grant ALLRP-586858-2023
and the NSERC Discovery Grants program under Grant RGPIN-2025-02094.}}
\maketitle
\vspace{-2\baselineskip}
{\centering\small
\textsuperscript{1}\,Institute for Quantum Computing, University of Waterloo, Waterloo, ON N2L~3G1, Canada\par
\textsuperscript{2}\,Perimeter Institute for Theoretical Physics, Waterloo, ON N2L~2Y5, Canada\par
\textsuperscript{3}\,Dahlem Center for Complex Quantum Systems, Freie Universit\"at Berlin, Berlin, Germany\par
\textsuperscript{4}\,Department of Applied Mathematics, University of Waterloo, Waterloo, ON N2L~3G1, Canada\par}
\medskip

\begin{abstract}
We give a single-letter characterization of the capacity region of
the general two-receiver discrete memoryless broadcast channel
without feedback, a problem posed by Cover in 1972. For private
messages, the region is the closure of a union of rectangles, each
determined by a single use of the channel and a fixed number of
finite auxiliary random variables satisfying a stationarity
condition. We show that, for the Blackwell channel, two of these
alphabets must grow without bound as the rate pair approaches a
particular boundary point. We also give a stationary extension of
Marton's inner bound that coincides with the capacity region of
the general~broadcast~channel.
\end{abstract}

\begin{IEEEkeywords}
Auxiliary random variables, broadcast channels, capacity region,
cardinality bounds, hidden Markov processes, stationarity.
\end{IEEEkeywords}

\section{Introduction}\label{sec:intro}
Consider a discrete memoryless broadcast channel $W(y,z\mid x)$
without feedback. A sender wishes to communicate independent
messages to receivers $Y$ and $Z$ at rates $R_1$ and $R_2$,
respectively. Which rate pairs are simultaneously achievable?
This question goes back to Cover~\cite{Cover,Cover98}. For
degraded broadcast channels, superposition coding achieves
capacity~\cite{Bergmans,Gallager}. Gel'fand~\cite{Gelfand}
determined the capacity region of the Blackwell channel, and
Marton~\cite{Marton} and Pinsker~\cite{Pinsker} independently
determined it for all deterministic broadcast channels. In fact,
as Gel'fand and Pinsker~\cite{GP} showed, Marton's inner bound
is tight whenever either output is a deterministic function of
the input.

For a general broadcast channel there is a simple multiletter
answer to Cover's question. The capacity region is the closure
of the union of the rectangles
\begin{equation}\label{eq:product}
 \begin{aligned}
 0\le R_1&\le \frac1n I(U;Y^n),\\
 0\le R_2&\le \frac1n I(V;Z^n)
 \end{aligned}
\end{equation}
over all $n\ge1$ and all distributions
$p(u)p(v)p(x^n\mid u,v)W^{\otimes n}(y^n,z^n\mid x^n)$.
For achievability, use independent random codes for $U$ and $V$
over successive blocks of length $n$. For the converse, take
$U$ and $V$ to be the messages and apply Fano's inequality.
See~\cite{GGNY} for the sum rate and~\cite{SV} for a more general
information-spectrum formula. The difficulty is that even for
the Blackwell channel, setting $n=1$ in~\eqref{eq:product}
entails a strict loss in sum rate~\cite[Appendix~II]{Marton}.

We show that one use of $W$ suffices if each output is augmented
by an auxiliary random variable accounting for information in the
subsequent outputs. More precisely, Theorem~\ref{thm:main} gives
the capacity region as the closure of the union of the rectangles
\[
 \begin{aligned}
 0\le R_1&\le I(U;Y,A'),\\
 0\le R_2&\le I(V;Z,B')
 \end{aligned}
\]
over joint distributions of the form~\eqref{eq:law} satisfying
\[
 (S,A,B)\deq(S',A',B').
\]
The primes refer to the next time instant, so stationarity means
that each triple $(s,a,b)$ has the same probability at the two
instants. As in~\eqref{eq:product}, $U$ and $V$ are independent,
and both may be taken uniform on the input alphabet. The two
inequalities must hold for the same joint distribution. There is
no optimization over block length, although the sizes of the
auxiliary alphabets may depend on the desired accuracy.

To see where the auxiliary random variables come from, take an
arbitrary block code and delay transmission by one block. While
reading the message symbols of the current block, the sender
transmits the codeword for the preceding block. All the observations
needed to decode a given message symbol now come after that symbol.
At time $i$, let $S_i$ record the position in the block, the codeword
being transmitted and the message symbols read so far. Let
$A_i$ and $B_i$ record the position and the respective outputs
from time $i$ through the end of the following block.
Then $A_i$ can be recovered from $(Y_i,A_{i+1})$ and $B_i$ from
$(Z_i,B_{i+1})$. Choosing the position uniformly at random makes
the joint law of $(S_i,A_i,B_i)$ invariant under a shift by one
symbol. This gives the converse.

For the direct part we are given a joint distribution satisfying
\eqref{eq:law} and~\eqref{eq:stationarity}. Now $A_{i+1}$ need
not be a function of the subsequent outputs at receiver~1.
Suppose, however, that at the end of a block of length $m$ we give
the receiver $A_{m+1}$. Starting with this variable and
$Y^m$, the receiver can run the recursion backwards to generate
$A_{i+1}$ for any $i$. The point is that, given $Y^m$, the
additional information about $U^m$ supplied by $A_{m+1}$ is at most
$I(S;A)$ bits for the entire block (Lemma~\ref{lem:charge}).
The corresponding bound at receiver~2 is $I(S;B)$. We can therefore
dispense with the two terminal variables at a cost per channel use
that tends to zero.

Conditions related to \eqref{eq:stationarity} arise in the coding
theorem of Venkataramanan and Pradhan~\cite{VP} for broadcast
channels with feedback. Sabag, Permuter, and Pfister~\cite{SPP}
used the stationary distribution of a recursion on channel outputs
to bound the feedback capacity of unifilar finite-state channels.

In Theorem~\ref{thm:main} the auxiliary alphabet sizes cannot in
general be bounded in terms of the channel alone. For Marton's inner
bound, Gohari and Anantharam~\cite{GA} bounded the cardinalities
of the auxiliary random variables in terms of the input alphabet size.
Further restrictions on the distributions that maximize Marton's
sum rate were obtained in~\cite{GEA}. Anantharam, Gohari, and
Nair~\cite{AGN} sharpened the cardinality bounds and showed that
randomized time division exhausts Marton's region for binary inputs.
For the Blackwell channel, Marton's region is the capacity region.
Yet in Theorem~\ref{thm:main}, to come within $\delta$ of the maximum
of $2R_1+R_2$ on this same channel, both $|\Sset|$ and $|\mathcal B|$
must exceed $2^{1/(16\sqrt{\delta})-3}$ (Theorem~\ref{thm:gap}).
In particular, the closure is essential. For fixed $|\Sset|$ we
give explicit inner and outer approximations using a variational
characterization of the entropy rate of a hidden Markov process
(Theorem~\ref{thm:entropyrate}). It remains to bound $|\Sset|$
effectively in terms of $W$ and the desired accuracy. For rational
$W$, such a bound would give a computable
characterization~\cite[pp.~262--263]{CK}.

The lower bound on $|\Sset|$ and $|\mathcal B|$ relies on the
independence of $U$ and $V$. If we allow $U$ and $V$ to be
correlated and use binning, we obtain a stationary extension of
Marton's inner bound that is tight for every $W$
(Proposition~\ref{prop:marton}). With $S,A,B$ constant
it reduces to the usual Marton region. For the Blackwell channel
one can then take $U=Y$, $V=Z$ and the common auxiliary $C$
constant. The binning penalty $I(Y;Z)$
gives precisely the sum rate constraint $R_1+R_2\le H(Y,Z)$.
Thus constant $S,A,B$ suffice for this channel. In a recent
example of Huang, Liu, and Liu~\cite{HLL}, applying Marton's
bound to two uses gives a strictly larger sum rate per use than
applying it to one. Hence $S,A,B$ cannot always be taken constant.
Whether their cardinalities in Proposition~\ref{prop:marton} can
be bounded in terms of the channel alphabets alone remains open.

Yassaee, Aref, and Gohari derived Marton's inner bound both from a
one-shot bound~\cite{YAG13} and by analyzing the output statistics
of random binning~\cite{YAG14}. On the converse side, Geng, Gohari,
Nair, and Yu~\cite{GGNY} exhibited a product of two semideterministic
channels for which Marton's bound is tight and the $UV$ outer
bound of Nair and El~Gamal~\cite{NE} is loose. Subsequent refinements
of the outer bound use auxiliary receivers~\cite{GN,GLN}. When
there is also a common message for both receivers, the inner bounds
of Gel'fand and Pinsker~\cite{GP} and Liang and Kramer~\cite{LK}
are equivalent~\cite{LKP}, and the outer bound of Liang, Kramer,
and Shamai~\cite{LKS} admits a simpler description due to
Nair~\cite{N11}. Corollary~\ref{cor:common} gives the capacity
region with a common message by adjoining a third independent
auxiliary to the two in Theorem~\ref{thm:main}.

A private message in this paper is intended for one receiver,
with no restriction on what the other receiver may learn about
it. Requiring confidentiality leads to a different capacity
problem for both classical~\cite{CKconf,GKP} and quantum broadcast
channels~\cite{SHF,BGSS}. For classical messages and quantum
outputs, the Marton inner bound~\cite{SW} can also be obtained by
nonunique decoding~\cite{SHH}. For bounds on the rates of entanglement
generation over a quantum broadcast channel, see~\cite{HLRS}.

Li~\cite{Li} asked for the lowest level of his linear entropy
hierarchy at which membership in the broadcast channel capacity
region can be expressed. He placed his formula for general networks
in $\Pi_{17}^H$ and observed that the first existential level would
suffice if Marton's inner bound were tight. We show that one
block of existential quantifiers suffices for the closed region
without this assumption (Theorem~\ref{thm:logic}). Even for
the Blackwell channel the quantifiers cannot all be eliminated.
Whether a purely universal formula suffices remains open.
To include the boundary we use countably supported random variables
of finite entropy. With finite random variables, the capacity
region is obtained by projecting an affine slice of the entropic
region and taking the closure (Theorem~\ref{thm:cone}).

\section{Capacity Region}\label{sec:main}
\subsection{Channel Model}
Let $W(y,z\mid x)$ be a discrete memoryless broadcast channel with
finite nonempty alphabets $\X,\mathcal Y,\mathcal Z$.
For positive integers $n,M_1,M_2$, an $(n,M_1,M_2)$ code
consists of an encoder $\varphi:[M_1]\times[M_2]\to\X^n$ and two decoders
$\psi_1:\mathcal Y^n\to[M_1]$ and $\psi_2:\mathcal Z^n\to[M_2]$, where
$[M]=\{1,\ldots,M\}$. Let $J_1,J_2$ be independent and uniform
on their respective message sets. For $X^n=\varphi(J_1,J_2)$, the
conditional distribution of the outputs is
\[
 W^{\otimes n}(y^n,z^n\mid x^n)=\prod_{i=1}^n W(y_i,z_i\mid x_i).
\]
The average probability of error is
\[
 P_e^{(n)}=\Pr\{\psi_1(Y^n)\ne J_1\text{ or }\psi_2(Z^n)\ne J_2\}.
\]
We say that $(R_1,R_2)\in\mathbb R_+^2$ is achievable if a sequence
of codes satisfies $P_e^{(n)}\to0$ and, for each $j\in\{1,2\}$,
$\liminf_{n\to\infty} n^{-1}\log M_j\ge R_j$. The capacity region $\C(W)$ is
the closure of the set of achievable rate pairs. Throughout,
$k=|\X|$, logarithms are to base two, and $\hbin$ denotes the binary
entropy function.

\ifdim\pagetotal>.70\textheight\newpage\fi
\subsection{Statement of the Theorem}
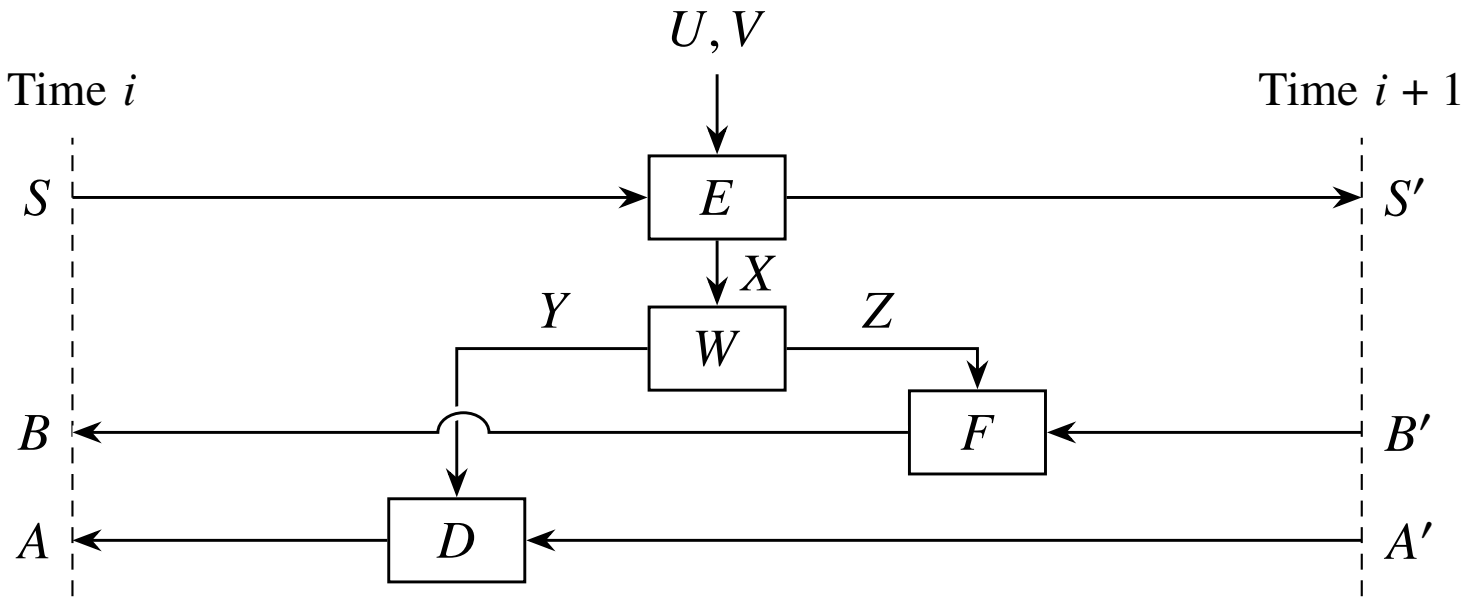
\begin{figure}[!t]
\centering
\begin{tikzpicture}[x=.82cm,y=.84cm,>=Stealth,line width=.55pt,
 font=\small,block/.style={draw,minimum width=9mm,minimum height=5.5mm,inner sep=1pt},
 note/.style={font=\footnotesize}]
\foreach \x in {0,10.4}{\draw[densely dashed,thin] (\x,-.44)--(\x,3.17);}
\node[block] (e) at (5.2,2.70) {$E$};
\node[block] (w) at (5.2,1.51) {$W$};
\node[block] (d) at (3.1,0) {$D$};
\node[block] (f) at (7.3,.85) {$F$};
\draw[->] (0,2.70) node[left] {$S$} -- (e);
\draw[->] (e) -- (10.4,2.70) node[right] {$S'$};
\draw[->] (5.2,3.67) node[above] {$U,V$} -- (e);
\draw[->] (e) -- node[right] {$X$} (w);
\draw[->] (w.west) -| node[pos=.24,above] {$Y$} (d.north);
\draw[->] (w.east) -| node[pos=.24,above] {$Z$} (f.north);
\draw[->] (10.4,0) node[right] {$A'$} -- (d);
\draw[->] (d) -- (0,0) node[left] {$A$};
\draw[->] (10.4,.85) node[right] {$B'$} -- (f);
\draw[->,preaction={draw=white,line width=2.6pt,-}]
 (f) -- (3.36,.85) arc[start angle=0,end angle=180,x radius=.169cm,y radius=.13cm]
 -- (0,.85) node[left] {$B$};
\node[note] at (0,3.55) {Time $i$};
\node[note] at (10.4,3.55) {Time $i+1$};
\end{tikzpicture}
\caption{Auxiliary random variables for one use of the channel.
Given $S'$, the pair $(A',B')$ has conditional distribution $K$
and is conditionally independent of $(S,U,V,X,Y,Z)$. The arrows
from right to left specify the conditional distributions $D$ and $F$.}
\label{fig:cut}
\end{figure}

Consider the finite auxiliary random variables
$U,V,S,S',A,A',B,B'$. Let $\mathcal P(W)$ consist of all joint
distributions of these auxiliaries and $(X,Y,Z)$ of the form
\begin{equation}\label{eq:law}
\begin{aligned}
 &p(s)p(u)p(v)\,E(x,s'\mid s,u,v)\,W(y,z\mid x)\\
 &\qquad{}\cdot K(a',b'\mid s')\,D(a\mid a',y)\,F(b\mid b',z)
\end{aligned}
\end{equation}
that satisfy
\begin{equation}\label{eq:stationarity}
 (S,A,B)\deq(S',A',B').
\end{equation}
Here $E,K,D,F$ are conditional distributions. Primes indicate the
next time instant, with the same alphabet (Fig.~\ref{fig:cut}).
Equation~\eqref{eq:stationarity} means that for every $(s,a,b)$,
\[
 \Pr\{S=s,A=a,B=b\}=\Pr\{S'=s,A'=a,B'=b\}=p(s)K(a,b\mid s).
\]
The two triples may be dependent, and their values need not agree.

\begin{theorem}\phantomsection\label{thm:main}
The capacity region of the discrete memoryless broadcast channel with
two private messages is the closure of the set of all nonnegative
rate pairs $(R_1,R_2)$ satisfying
\begin{equation}\label{eq:capacity}
 \begin{aligned}
 R_1&\le I(U;Y,A'),\\
 R_2&\le I(V;Z,B')
 \end{aligned}
\end{equation}
for some joint distribution in $\mathcal P(W)$.

The region is unchanged if we impose all three of the following restrictions.

\noindent\textup{(i)} $U$ and $V$ are independent and uniform on $\X$.

\noindent\textup{(ii)} For some functions $x,f,g,h$,
\begin{equation}\label{eq:maps}
 X=x(S),\qquad S'=f(S,U,V),\qquad A=g(A',Y),\qquad B=h(B',Z).
\end{equation}

\noindent\textup{(iii)} The rate constraints in \eqref{eq:capacity} are replaced by
\[
 \begin{aligned}
 R_1&\le I(U;A'),\\
 R_2&\le I(V;B').
 \end{aligned}
\]
\end{theorem}

The same distribution must satisfy both inequalities. Equivalently,
a nonnegative pair $(R_1,R_2)$ belongs to $\C(W)$ if and only if
for every $\epsilon>0$ there is a law in $\mathcal P(W)$ for which
\[
 R_1\le I(U;Y,A')+\epsilon,\qquad R_2\le I(V;Z,B')+\epsilon.
\]
Here the auxiliary alphabets may depend on $\epsilon$.

Part~(iii) is a statement about the region obtained by varying the
distribution. For a fixed distribution, dropping $Y$ or $Z$ can
strictly decrease the mutual information. For instance, let $Y=X$, let $Z$ be constant, and let
$S,U,V$ be independent fair bits. Take $X=S$, $S'=S\oplus U$,
$A'=S'$, $A=Y$, and $B=B'$ constant. Both triples have the same law,
yet $I(U;Y,A')=1$ and $I(U;A')=0$.

To see the role of delay, start with any $x(u,v)$. Let $S$ be an
independent copy of $(U,V)$, set $S'=(U,V)$, and transmit $X=x(S)$.
Set $A=Y$, $B=Z$, and $K(\cdot\mid s')=W(\cdot\mid x(s'))$. Then
\eqref{eq:stationarity} holds, and the conditional law of $(A',B')$
given $(U,V)$ is precisely the output law of $W$ at $x(U,V)$.
In the converse we apply the same idea to an entire codeword.

\subsection{Proof of Achievability}
Fix a law in $\mathcal P(W)$. We use it to construct a channel
from two independent input words $U^m,V^m$ to the output words
$Y^m,Z^m$. The block mutual informations will be at least $m$ times the
corresponding terms in \eqref{eq:capacity}, up to a constant
independent of $m$.

\emph{The induced channel.}
Draw $(S_1,U^m,V^m)$ according to
$p_S\,p_U^{\otimes m}p_V^{\otimes m}$. At time $i$, draw
$(X_i,S_{i+1})$ according to $E(\cdot,\cdot\mid S_i,U_i,V_i)$
and send $X_i$ through $W$. Since $(U_i,V_i)$ is independent of
$S_i$ and $S\deq S'$ by \eqref{eq:stationarity}, induction gives
$S_i\sim p_S$ for $1\le i\le m+1$.

\emph{The backward recursions.}
For the analysis only, draw $(A_{m+1},B_{m+1})$ according to
$K(\cdot,\cdot\mid S_{m+1})$. For $i=m,\ldots,1$, draw $A_i$ from
$D(\cdot\mid A_{i+1},Y_i)$ and $B_i$ from
$F(\cdot\mid B_{i+1},Z_i)$, using independent randomization at
each step. We claim that the variables at time $i$ have joint
law \eqref{eq:law}, with $(S_{i+1},A_{i+1},B_{i+1})$ in place
of $(S',A',B')$.

Indeed, given $S_{i+1}$, the pair $(A_{i+1},B_{i+1})$ depends only on
the subsequent input symbols and the randomization used after time
$i$, including the subsequent channel noise. Hence
\[
 (A_{i+1},B_{i+1})\ind(S_i,U_i,V_i,X_i,Y_i,Z_i)\mid S_{i+1}.
\]
It remains to show that for $p_S(s)>0$,
\[
 \Pr\{A_{i+1}=a,B_{i+1}=b\mid S_{i+1}=s\}=K(a,b\mid s).
\]
This holds by construction for $i=m$. If it holds at $i$, the
factorization \eqref{eq:law} follows at that time, so
\eqref{eq:stationarity} gives
$\Pr\{S_i=s,A_i=a,B_i=b\}=p_S(s)K(a,b\mid s)$.
This proves the claim by backward induction.

\begin{lemma}\phantomsection\label{lem:charge}
For every $m\ge1$ the induced channel satisfies
\begin{align}
 I(U^m;Y^m)&\ge m I(U;Y,A')-I(S;A),\label{eq:charge}\\
 I(V^m;Z^m)&\ge m I(V;Z,B')-I(S;B).\label{eq:charge2}
\end{align}
\end{lemma}
\begin{IEEEproof}
Suppose a genie gives receiver~1 the terminal variable $A_{m+1}$.
By the chain rule and independence of the $U_i$,
\begin{align*}
 I(U^m;Y^m,A_{m+1})
   &=\sum_{i=1}^m I(U_i;Y^m,A_{m+1}\mid U^{i-1})\\
   &\ge\sum_{i=1}^m I(U_i;Y^m,A_{m+1})\\
   &\ge\sum_{i=1}^m I(U_i;Y_i,A_{i+1})=mI(U;Y,A').
\end{align*}
The second inequality follows by data processing. From
$(Y^m,A_{m+1})$ the receiver can simulate $A_{i+1}$ by running
the recursion on $Y_m,\ldots,Y_{i+1}$. The last equality follows
from the joint law just established.

How much information did the genie supply? The Markov chain
$(U^m,Y^m)-S_{m+1}-A_{m+1}$ gives
\begin{align*}
 I(U^m;A_{m+1}\mid Y^m)
 &\le I(U^m,Y^m;A_{m+1})\\
 &\le I(S_{m+1};A_{m+1})=I(S;A),
\end{align*}
where the equality uses stationarity. Subtracting this term proves
\eqref{eq:charge}. The same argument at receiver~2 gives
\eqref{eq:charge2}.
\end{IEEEproof}

\emph{Coding.}
Fix $m$ and use the induced channel independently $L$ times,
drawing a fresh $S_1$ for each block. Write
\[
 a_m=\tfrac1m I(U^m;Y^m),\qquad b_m=\tfrac1m I(V^m;Z^m).
\]
Choose $R_1,R_2$ with $R_1=0$ or $0<R_1<a_m$ and $R_2=0$ or
$0<R_2<b_m$. Generate two independent codebooks
of sizes $\lceil 2^{mLR_1}\rceil$ and $\lceil 2^{mLR_2}\rceil$,
with codewords drawn independently according to
$p_{U^m}^{\otimes L}$ and $p_{V^m}^{\otimes L}$, respectively.
At rate zero the receiver always declares its sole message.

For $R_1>0$, receiver~1 looks for a unique codeword jointly typical
with its $L$ output blocks. For any transmitted pair of indices,
the transmitted words and channel outputs are i.i.d.\ across
the $L$ blocks under the random coding distribution. The correct
codeword and the output are therefore jointly typical with
probability tending to one. Each competing codeword is independent
of the output. For $0<\gamma<I(U^m;Y^m)-mR_1$, the probability
that a given competing codeword is jointly typical with the output
is at most $2^{-L(I(U^m;Y^m)-\gamma)}$ for sufficiently small
typicality tolerance and large $L$. The union bound gives vanishing
average error at receiver~1, and likewise at receiver~2.

Fix a pair of codebooks for which the probability that either
decoder errs is at most its ensemble average. Neither decoder
uses the encoder's randomization. For each message pair, choose
an input word whose conditional error probability is no larger
than the average over that randomization. This gives a deterministic
encoder. For arbitrary $n\ge m$, take $L=\lfloor n/m\rfloor$ and
append $n-mL$ fixed input symbols. The receivers ignore the extra
outputs and $mL/n\to1$.

Taking the closure in the rates gives
$[0,a_m]\times[0,b_m]\subseteq\C(W)$. In particular, for any pair
satisfying \eqref{eq:capacity},
\[
 \bigl(\min\{R_1,a_m\},\min\{R_2,b_m\}\bigr)\in\C(W).
\]
By Lemma~\ref{lem:charge} the two coordinates differ from their
targets by at most $I(S;A)/m$ and $I(S;B)/m$, respectively.
The law is fixed, so letting $m\to\infty$ proves achievability,
including points on the axes. The outer closure in
Theorem~\ref{thm:main} follows since $\C(W)$ is closed.

\subsection{Proof of the Converse}
We show that the formula with all three restrictions in
Theorem~\ref{thm:main} contains every achievable rate pair after
closure. The idea is to transmit each codeword one block late.
While transmitting the preceding codeword, the encoder reads the
symbols of the current messages. All the observations needed to
decode a symbol then occur after it.

\emph{Reduction to $k$-ary messages.}
Consider a length-$n$ code with average error probability
$e\le1/2$. The joint decoding regions for distinct message pairs
are disjoint. Thus the success probabilities of all pairs mapped
to a given input word sum to at most one. Summing over input
words yields
\[
 (1-e)M_1M_2\le k^n.
\]
For $k=1$ the region consists of the origin, attained with constant
auxiliaries. Let $k\ge2$ and put
$d_j=\min\{n,\lfloor\log_k M_j\rfloor\}$. Then
$k^{d_j}\le M_j\le k^{d_j+1}$. For $d_j<n$ both inequalities follow
from the definition. For $d_j=n$ the upper bound follows from
$M_j\le M_1M_2\le 2k^n\le k^{n+1}$.

Restrict the message sets to their first $k^{d_1}$ and $k^{d_2}$
elements and replace each decoder decision outside its restricted
set by a fixed element of that set. The resulting average error
probability satisfies
\[
 e'\le\frac{M_1M_2}{k^{d_1}k^{d_2}}e\le k^2e .
\]
Identify the restricted sets with $\X^{d_1}$ and $\X^{d_2}$.

\emph{Delayed transmission.}
Let the words $U_b^n,V_b^n$, $b\in\mathbb Z$, be mutually independent
and uniform on $\X^n$. Write $c(u^n,v^n)$ for the codeword assigned
to the first $d_1$ symbols of $u^n$ and the first $d_2$ symbols of
$v^n$. In block $b$ transmit $X_b^n=c(U_{b-1}^n,V_{b-1}^n)$ and
denote the output words by $Y_b^n,Z_b^n$. Receiver~1 can therefore
recover the first $d_1$ symbols of $U_b^n$ from $Y_{b+1}^n$ with
probability of error at most $e'$, and similarly for receiver~2.

\emph{Choice of auxiliaries.}
Fix $b$ and choose $Q$ uniformly on $[n]$, independently of all
blocks. Write $Y_{b,i}^n=(Y_{b,i},\ldots,Y_{b,n})$ and similarly
for $Z$. At position $Q=i$ let
\[
 (U,V,X,Y,Z)=(U_{b,i},V_{b,i},X_{b,i},Y_{b,i},Z_{b,i})
\]
and set
\[
 \begin{aligned}
 S&=(i,X_b^n,U_b^{i-1},V_b^{i-1}),\\
 A&=(i,Y_{b,i}^n,Y_{b+1}^n),\qquad
 B=(i,Z_{b,i}^n,Z_{b+1}^n).
 \end{aligned}
\]
The primed triple is the triple one position later. If $i<n$,
\[
 \begin{aligned}
 S'&=(i+1,X_b^n,U_b^{i},V_b^{i}),\\
 A'&=(i+1,Y_{b,i+1}^n,Y_{b+1}^n),\qquad
 B'=(i+1,Z_{b,i+1}^n,Z_{b+1}^n).
 \end{aligned}
\]
If $i=n$, we pass to the first position of block $b+1$. With
$\varnothing$ denoting the empty word,
\[
 \begin{aligned}
 S'&=(1,X_{b+1}^n,\varnothing,\varnothing),\\
 A'&=(1,Y_{b+1}^n,Y_{b+2}^n),\qquad
 B'=(1,Z_{b+1}^n,Z_{b+2}^n).
 \end{aligned}
\]
In particular, $A'$ contains $Y_{b+1}^n$ at every position, including
the last. All the alphabets are finite.

\emph{Stationarity and factorization.}
Averaging over the $n$ possible positions makes the law invariant
under a shift by one symbol~\cite{Gray}. Indeed, shifting the last
position to the first replaces $b$ by $b+1$, which leaves the law
of the blocks unchanged. This proves \eqref{eq:stationarity}.

The symbols $U,V$ are independent, uniform on $\X$, and independent
of $S$. The encoder sends the $i$th letter of $X_b^n$ and appends
$U,V$ to the two prefixes. At $i=n$ the prefixes are now complete
words. The encoder forms $c(U_b^n,V_b^n)$ and clears both prefixes.
Thus $X=x(S)$ and $S'=f(S,U,V)$. To recover $A$ from $(A',Y)$
when $i<n$, prepend $Y$ to the suffix. When $i=n$, the suffix is
$Y$ alone, the first word of $A'$ becomes the second word of $A$,
and $Y_{b+2}^n$ is discarded. This gives $A=g(A',Y)$, and the same
rule gives $B=h(B',Z)$.

The current outputs have law $W(\cdot,\cdot\mid X)$ given
$(S,U,V,X,S')$. Given $S'$, the outputs recorded in $A',B'$
can be generated from the stored codeword and prefixes using only
subsequent message symbols and subsequent channel noise. Hence
$(A',B')\ind(S,U,V,X,Y,Z)\mid S'$. Taking $K$ to be their conditional
law given $S'$ proves \eqref{eq:law}.

\emph{Rate bounds.}
The position $Q$ is independent of $U$ and is determined by $A'$.
Thus
\[
 I(U;A')=I(U;A'\mid Q)=\frac1n\sum_{i=1}^n I(U;A'\mid Q=i).
\]
For $i\le d_1$, the first decoder applied to $Y_{b+1}^n$ gives an
estimate of $U$ with conditional error probability at most $e'$.
The remaining terms are nonnegative. For $e'\le1/2$, Fano's
inequality gives
\[
 I(U;A')\ge\frac{d_1}{n}\bigl(\log k-\hbin(e')-e'\log k\bigr).
\]
The same bound holds for $I(V;B')$ with $d_2$ in place of $d_1$.

Now take a sequence of codes achieving $(R_1,R_2)$. Since
$d_j\log k\ge\log M_j-\log k$ and $e'\le k^2e\to0$,
\[
 \liminf_{n\to\infty} I(U;A')\ge R_1,\qquad
 \liminf_{n\to\infty} I(V;B')\ge R_2 .
\]
For each $n$, replace each target rate by the smaller of that rate
and the corresponding mutual information. The resulting rate pairs satisfy the restricted
formula and converge to $(R_1,R_2)$. Since the restricted region
after closure is contained in the region of \eqref{eq:capacity},
this proves the converse and all three restrictions.\hfill\IEEEQED

\subsection{Stationarity for Fixed Functions}\label{sec:checking}
Fix the functions in \eqref{eq:maps} and take $U,V$ independent and
uniform on $\X$. Define
\begin{align*}
 P_{st}&=k^{-2}\bigl|\{(u,v):f(s,u,v)=t\}\bigr|,\\
 Q_s(a,b\mid a',b')&=\sum_{y,z}W(y,z\mid x(s))\,\one\{g(a',y)=a,\ h(b',z)=b\}.
\end{align*}
Regard $p$ as a row vector and each
$K_s=K(\cdot,\cdot\mid s)$ as a column vector. Stationarity is
equivalent to
\begin{equation}\label{eq:poly}
 p=pP,\qquad K_s=\sum_t P_{st}\,Q_s K_t\quad (p(s)>0).
\end{equation}
The first equation gives $S\deq S'$. Given $S=s$, the channel
outputs have law $W(\cdot,\cdot\mid x(s))$ independently of $S'$.
Hence the sum on the right is the conditional law of $(A,B)$ given
$S=s$, which must agree with $K_s$.

We can impose the second equation for every $s\in\Sset$ without
changing the rates. Since the support of $p$ is closed under $P$,
the equations there involve only $K_s$ with $p(s)>0$. Hold these
vectors fixed and iterate the affine map in \eqref{eq:poly} on the
remaining probability vectors. The Ces\`aro averages have a limit
point by compactness, and every such point is fixed since applying
the map to the average of $N$ iterates changes each entry by at most
$1/N$. The same argument applied separately to $p\mapsto pP$ and to
the map on all the $K_s$ gives a solution for every choice of
$x,f,g,h$.

For fixed alphabets there are finitely many choices of the four
functions. With \eqref{eq:poly} imposed for every $s$, each choice
gives two polytopes, one for $p$ and one for $K$. For
$\lambda_1,\lambda_2\ge0$, put
\[
 J(p,K)=\lambda_1 I(U;A')+\lambda_2 I(V;B').
\]
The input laws of $U$ and $V$ are fixed, and each of
$P_{A'\mid U}$ and $P_{B'\mid V}$ is affine in either $p$ or $K$
when the other is held fixed. Convexity of mutual information in
the channel law therefore makes $J$ convex in each argument
separately. Writing $p=\sum_i\alpha_i\widetilde p_i$ and
$K=\sum_j\beta_j \widetilde K_j$ as convex combinations of vertices gives
\[
 J(p,K)\le\sum_{i,j}\alpha_i\beta_j J(\widetilde p_i,\widetilde K_j)
         \le\max_{i,j}J(\widetilde p_i,\widetilde K_j).
\]
Thus it suffices to enumerate vertex pairs to maximize any such
weighted sum at fixed alphabet sizes. For rational $W$ the vertices
are rational. Taking $(\lambda_1,\lambda_2)=(1,0)$ and $(0,1)$
bounds both rates by the same convex combination of the corresponding
corners of the vertex rectangles. By time sharing and
Theorem~\ref{thm:main}, the closed convex hull of these rectangles
over all choices of functions and finite alphabet sizes is $\C(W)$.

\begin{cor}\phantomsection\label{cor:split}
Theorem~\ref{thm:main} holds, with or without the restrictions
\textup{(i)--(iii)}, if $K(a',b'\mid s')$ in \eqref{eq:law} is
replaced by $K^{(1)}(a'\mid s')K^{(2)}(b'\mid s')$ and
\eqref{eq:stationarity} is replaced by
\[
 (S,A)\deq(S',A'),\qquad (S,B)\deq(S',B').
\]
\end{cor}
\begin{IEEEproof}
Given a law in $\mathcal P(W)$, take $K^{(1)}$ and $K^{(2)}$ to be
the two marginals of $K$. Replacing $K$ by their product preserves
the laws of $(S,U,V,X,S',Y,A',A)$ and $(S,U,V,X,S',Z,B',B)$.
Both marginal stationarity conditions follow, and the rate bounds
are unchanged.

Conversely, use the same induced channel for both receivers. For
receiver~1 the backward induction and the proof of
\eqref{eq:charge} use only $K^{(1)}$, $D$ and the first stationarity
condition. For receiver~2 the corresponding argument uses only
$K^{(2)}$, $F$ and the second condition. The random coding argument
then applies without change.
\end{IEEEproof}
In this formulation the two receiver laws depend on $W$ only through
$W_{Y\mid X}$ and $W_{Z\mid X}$, respectively. This recovers the
usual marginal property of broadcast channels~\cite{Bergmans,Sato}.

\section{Extensions}\label{sec:extensions}
\subsection{Prescribed Source Distributions}
In Section~\ref{sec:logic} we shall need the converse construction
with prescribed symbol distributions and small symbol error probabilities.

\begin{lemma}\phantomsection\label{lem:source}
Let $U,V$ be independent finite random variables with
$(H(U),H(V))\in\C(W)$. For every $\epsilon>0$ there is a law in
$\mathcal{P}(W)$ with the given source distributions, deterministic
kernels $E,D,F$, and estimates $\widehat U(A'),\widehat V(B')$ such that
\[
 \Pr\{(\widehat U,\widehat V)\ne(U,V)\}<\epsilon .
\]
\end{lemma}
\begin{IEEEproof}
We repeat the block construction in the converse to
Theorem~\ref{thm:main}. The encoder $c$ now compresses a prefix of
each source block and sends the two indices using a channel code.
Omitting a short suffix allows room for compression overhead even
at a boundary point of $\C(W)$.

Put $r_1=H(U),r_2=H(V)$ and choose $0<\eta<\min(1,\epsilon/3)$.
Choose an achievable pair with each positive $r_j$ approximated
closely enough that the corresponding rate exceeds $(1-\eta/2)r_j$.
Along a reliable sequence of codes for this pair, we then have
$\log M_j\ge n(1-\eta/2)r_j$ for all large $n$.
For each source compress the first
$\lfloor(1-\eta)n\rfloor$ symbols of an i.i.d.\ block of length $n$
by a fixed-length source code. For $r_j>0$ the typical set fits in
the message set with vanishing probability of overflow, since
$(1-\eta)(r_j+\gamma)<(1-\eta/2)r_j$ for sufficiently small
$\gamma>0$. Constant sources need only one index.

The compressed indices need not be uniform. Apply a cyclic shift
to each message set and invert it at the corresponding decoder.
Averaged over independent uniform shifts, the channel error is exactly
the original uniform-message error. Fix two shifts with error at most
this average. Guess the omitted symbols by constants. The probability
of an error in either stream at a uniform position is at most
$\eta+1/n$ plus the two compression errors and the channel error.
This is below $\epsilon$ for large enough $n$.

Use this map $c$ in the converse construction, drawing the source
blocks independently according to $p_U^{\otimes n}$ and
$p_V^{\otimes n}$. The two symbols at the chosen position are independent of
$S$ and of each other, and the uniform position still gives
\eqref{eq:stationarity}. Thus \eqref{eq:law} and \eqref{eq:maps}
hold as before. Each of $A'$ and $B'$ specifies the position and
the output block needed by the corresponding decoder.
\end{IEEEproof}

Every $(r_1,r_2)\in\C(W)$ admits such independent sources on $\X$.
Indeed, $0\le r_j\le\log k$ and entropy varies continuously from zero
to $\log k$ along the segment joining a point mass to the uniform law.

\subsection{An Independent Common Message}
Suppose a third independent uniform message of rate $R_0$ must be
recovered by both receivers. An error occurs if either receiver fails
to recover its private message or the common message. In
\eqref{eq:law}, introduce a finite auxiliary $U_0$ independent of
$(S,U,V)$ and replace $E$ by $E(x,s'\mid s,u_0,u,v)$.
Keep \eqref{eq:stationarity}.

\begin{cor}\phantomsection\label{cor:common}
The capacity region with a common message is the closure of the union,
over the preceding laws, of the nonnegative rate triples satisfying
\begin{align*}
 R_0&\le\min\{I(U_0;Y,A'),I(U_0;Z,B')\},\\
 R_1&\le I(U;Y,A'),\\
 R_2&\le I(V;Z,B').
\end{align*}
The auxiliaries $U_0,U,V$ may all be taken uniform on $\X$, with
the functions in \eqref{eq:maps} modified only by taking
$S'=f(S,U_0,U,V)$.
\end{cor}
\begin{IEEEproof}
Apply Lemma~\ref{lem:charge} to each of the four pairs
$(U_0,Y)$, $(U,Y)$, $(U_0,Z)$ and $(V,Z)$. For each pair, the other
two independent message symbols can be included in the randomization
of the encoder. For instance,
\[
 I(U_0^m;Y^m)\ge mI(U_0;Y,A')-I(S;A).
\]
Generate three independent codebooks. Each receiver decodes the
common message and its private message separately. A union bound over the four
decisions and the same limiting argument as in Theorem~\ref{thm:main}
give achievability.

For the converse, joint success determines the message triple, so
$(1-e)M_0M_1M_2\le k^n$. For $k=1$ this suffices. For $k\ge2$ and
$e\le1/2$, set $d_j=\min\{n,\lfloor\log_k M_j\rfloor\}$ for
$j=0,1,2$. As before, $M_j\le k^{d_j+1}$ even when $d_j=n$, since
$M_j\le 2k^n$. Restricting the three message sets to sizes $k^{d_j}$
therefore gives error at most $k^3e$.

In the converse construction include the common prefix in $S$ and
form the next codeword from all three messages. The variables $A'$
and $B'$ contain the respective observations of that codeword.
At each of the first $d_0$ positions the common symbol can be
estimated from either observation with error at most $k^3e$.
Applying the conditional Fano bound at both receivers gives the
minimum in the first inequality. The private rates follow as before.
\end{IEEEproof}

\subsection{A Formulation With Binning}
To allow correlation between the private auxiliaries, replace
$p(u)p(v)$ in \eqref{eq:law} by $p(c,u,v)$ for finite $C,U,V$,
use $E(x,s'\mid s,c,u,v)$ and keep \eqref{eq:stationarity}.
Put $O_1=(Y,A')$ and $O_2=(Z,B')$. Consider the nonnegative rate
pairs satisfying
\begin{align}
 R_1 &\le I(C,U;O_1),\qquad R_2\le I(C,V;O_2),\label{eq:marton-i}\\
 R_1+R_2 &\le \min_{j=1,2} I(C;O_j)+I(U;O_1\mid C)+I(V;O_2\mid C)-I(U;V\mid C).
 \label{eq:marton-s}
\end{align}
\begin{prop}\phantomsection\label{prop:marton}
The closure of the union of the regions in
\eqref{eq:marton-i}--\eqref{eq:marton-s} is $\C(W)$.
With $S,A,B$ constant the formula reduces to the ordinary
one-use Marton region.
\end{prop}
\begin{IEEEproof}
Taking $C$ constant and $U,V$ independent recovers
\eqref{eq:capacity}. For the reverse inclusion, fix a law and
generate $m$ independent copies of $(C,U,V)$. The forward recursion
starting from an independent $S_1\sim p_S$ gives a conditional law
$p(x^m\mid c^m,u^m,v^m)$ for use with $W^{\otimes m}$. The backward
induction in the proof of Theorem~\ref{thm:main} applies unchanged,
since the triples are independent across positions.

We compare each term with positive coefficient in
\eqref{eq:marton-i}--\eqref{eq:marton-s} with its counterpart for
$W^{\otimes m}$. Consider $I(U;O_1\mid C)$ and put $T=A_{m+1}$.
Given $(Y^m,T)$, receiver~1 can generate $A_{i+1}$ by the backward
recursion with fresh independent randomization. The chain rule and
data processing give
\[
 H(U^m\mid C^m,Y^m,T)
 \le\sum_{i=1}^m H(U_i\mid C_i,Y_i,A_{i+1})
 =mH(U\mid C,O_1).
\]
Since $(U^m,C^m,Y^m)-S_{m+1}-T$ is a Markov chain,
\[
 I(U^m;T\mid C^m,Y^m)\le I(U^m,C^m,Y^m;T)
 \le H(S_{m+1})=H(S).
\]
Combining these bounds with $H(U^m\mid C^m)=mH(U\mid C)$ gives
\[
 I(U^m;Y^m\mid C^m)\ge m I(U;O_1\mid C)-H(S).
\]
The same argument applies to $I(V;O_2\mid C)$. Without conditioning
on $C^m$, it applies to the terms involving $C$ alone and to those
involving $(C,U)$ or $(C,V)$. The binning cost is exactly
$I(U^m;V^m\mid C^m)=mI(U;V\mid C)$.

Apply Marton's inner bound~\cite{Marton,GA} to $W^{\otimes m}$ with
auxiliaries $(C^m,U^m,V^m)$ and the conditional law above. After
division by $m$, each individual bound falls short by at most
$H(S)/m$ and the sum bound by at most $3H(S)/m$. For a nonzero
target pair, decrease each positive rate by an arbitrarily small
amount. For all sufficiently large $m$ the resulting pair satisfies
the normalized Marton inequalities, since a zero rate always
satisfies its individual bound. The origin is achievable directly.
Taking the closure proves the reverse inclusion.

Finally, when $S,A,B$ are constant, stationarity is automatic,
$E$ specifies an arbitrary $p(x\mid c,u,v)$ and the observations
reduce to $Y,Z$. This gives the ordinary Marton region.
\end{IEEEproof}

Writing $\mathcal M(W)$ for Marton's region, we also have
\[
 \C(W)=\cl\bigcup_{n\ge1}n^{-1}\mathcal M(W^{\otimes n}).
\]
For each $n$, taking $C$ constant and $U,V$ independent gives
\eqref{eq:product}. Conversely, coding over blocks of length $n$
achieves every pair in the normalized Marton region.
For deterministic channels take $C,S,A,B$ constant, $U=Y$ and $V=Z$.
The bounds become $R_1\le H(Y)$, $R_2\le H(Z)$ and
$R_1+R_2\le H(Y,Z)$, which give capacity upon taking the union over
input laws~\cite{Marton,Pinsker}.

\section{Evaluation Under a Cardinality Constraint}\label{sec:eval}
Fix the alphabet of the encoder auxiliary $S$. The two information rates of the
encoder can then be evaluated from the entropy rates of four hidden
Markov processes, with observations $Y$, $(U,Y)$, $Z$ and $(V,Z)$.
We first give two variational formulas for the entropy rate of a
general hidden Markov process. The same finite bound on the auxiliary
alphabet suffices to approximate both extrema to a prescribed accuracy.

\subsection{Bounds on the Entropy Rate of a Hidden Markov Process}
Fix a law $P_{SOS'}$ on finite alphabets with $P_S=P_{S'}$ and put
$s=|\Sset|$. Start with $S_1\sim P_S$ and at time $i$ draw
$(O_i,S_{i+1})$ from $S_i$ according to $P_{O,S'\mid S}$. The process
is stationary, so the entropy rate $h(O)=\lim_{m\to\infty}H(O^m)/m$
exists by subadditivity. We make no ergodicity assumption.

Classical bounds on $h(O)$ use finite windows of
observations~\cite{Birch}. We allow any pair of finite random variables
$T,T'$ jointly distributed with $(S,O,S')$ and satisfying
\begin{equation}\label{eq:tests}
 T\ind (O,S')\mid S,\qquad (S,T)\deq(S',T').
\end{equation}
We call such a pair a test. For each test put
\begin{equation}\label{eq:ab}
\begin{aligned}
 \underline h(T,T')&=H(O\mid T)-I(S';T,O\mid T'),\\
 \overline h(T,T')&=H(O\mid T)+I(S';T'\mid T,O).
\end{aligned}
\end{equation}

\begin{theorem}\phantomsection\label{thm:entropyrate}
For the process defined above,
\[
 \sup_{T,T'}\underline h(T,T')=h(O)=\inf_{T,T'}\overline h(T,T'),
\]
where the supremum and infimum are over the tests in \eqref{eq:tests}.
For any integer $\ell\ge0$, put
\[
 N_\ell(s)=\binom{\ell+s-1}{s-1},\qquad
 \eta_\ell(s)=\log\frac{\ell+s}{\ell+1}.
\]
Restrict the common alphabet of $T,T'$ to at most $N_\ell(s)$
letters. The maximum $\underline h_\ell$ of the lower bound and the
minimum $\overline h_\ell$ of the upper bound satisfy
\begin{equation}\label{eq:hmm-bound}
 h(O)-\eta_\ell(s)\le\underline h_\ell\le h(O)\le\overline h_\ell
                  \le h(O)+\eta_\ell(s).
\end{equation}
\end{theorem}

\begin{IEEEproof}
\emph{Bounds for an arbitrary test.}
Start $(S_1,T_1)$ with law $P_{ST}$. At each step draw
$(O_i,S_{i+1})$ from $S_i$ as above, then draw $T_{i+1}$ from
$(S_{i+1},T_i,O_i)$ according to $P_{T'\mid S',T,O}$.
If $(S_i,T_i)$ has law $P_{ST}$, the first condition in
\eqref{eq:tests} gives $(S_i,T_i,O_i,S_{i+1})\deq(S,T,O,S')$.
It follows that
\[
 (S_{i+1},T_i,O_i,T_{i+1})\deq(S',T,O,T').
\]
The second condition in \eqref{eq:tests} now gives
$(S_{i+1},T_{i+1})\deq(S,T)$, completing the induction.
The displayed joint law determines both quantities in \eqref{eq:ab}.
Thus the construction preserves them even if, in the original test,
$T'$ also depended on $S$ given $(S',T,O)$.

To compare $T_i$ with the past observations $O^{i-1}$, put
\[
 e_i=I(S_i;O^{i-1}\mid T_i),\qquad
 g_i=I(S_i;T_i\mid O^{i-1}).
\]
We claim that
\begin{align}
 e_{i+1}&\le I(S';T,O\mid T')+e_i-I(O_i;O^{i-1}\mid T_i),\label{eq:epot}\\
 g_{i+1}&\le I(S';T'\mid T,O)+g_i-I(O_i;T_i\mid O^{i-1}).\label{eq:gpot}
\end{align}
For \eqref{eq:epot}, adjoin $T_i$ to $O^i$ in $e_{i+1}$ and expand
first in $(T_i,O_i)$. The first term is $I(S';T,O\mid T')$.
The remaining term satisfies
\begin{align*}
 I(S_{i+1};O^{i-1}\mid T_i,O_i,T_{i+1})
 &\le I(S_{i+1};O^{i-1}\mid T_i,O_i)\\
 &\le e_i-I(O_i;O^{i-1}\mid T_i).
\end{align*}
The first inequality follows by the chain rule since
$T_{i+1}\ind O^{i-1}\mid(S_{i+1},T_i,O_i)$.
The second follows by data processing since
$(O_i,S_{i+1})\ind(O^{i-1},T_i)\mid S_i$.

For \eqref{eq:gpot}, adjoin $T_i$ to $T_{i+1}$ in $g_{i+1}$.
By the same data processing inequality,
\[
 I(S_{i+1};T_i\mid O^i)\le g_i-I(O_i;T_i\mid O^{i-1}).
\]
The remaining term $I(S_{i+1};T_{i+1}\mid T_i,O^i)$ is at most
$I(S';T'\mid T,O)$. Indeed, conditioning further on $O^{i-1}$ can
only reduce $H(T_{i+1}\mid T_i,O_i)$ and leaves
$H(T_{i+1}\mid S_{i+1},T_i,O_i)$ unchanged.

The identity
\[
 H(O_i\mid O^{i-1})-H(O\mid T)
 =I(O_i;T_i\mid O^{i-1})-I(O_i;O^{i-1}\mid T_i)
\]
and \eqref{eq:epot}--\eqref{eq:gpot} give
\[
 \underline h(T,T')+e_{i+1}-e_i
 \le H(O_i\mid O^{i-1})
 \le \overline h(T,T')+g_i-g_{i+1}.
\]
Sum over $i=1,\ldots,m$. The differences telescope, with $e_1=0$,
$g_1=I(S;T)$ and $e_{m+1},g_{m+1}\ge0$. Hence
\[
 m\underline h(T,T')\le H(O^m)\le m\overline h(T,T')+I(S;T).
\]
Since $I(S;T)\le\log s$, division by $m$ and passage to the limit
give both bounds on $h(O)$.

\emph{Tests from finite windows.}
To prove equality, we construct a single sequence of tests for both
bounds. Generate a stationary path of length $m$ and choose $J$
independently and uniformly in $[m]$. Take
$(S,O,S')=(S_J,O_J,S_{J+1})$ and
\[
 T=(J,O^{J-1}),\qquad
 T'=\begin{cases}
 (J+1,O^J),&J<m,\\
 (1,\varnothing),&J=m.
 \end{cases}
\]
The Markov property and the uniform choice of phase give \eqref{eq:tests}.
By the chain rule $H(O\mid T)=H(O^m)/m$. Since $T'$ is a function
of $(T,O)$, we have $I(S';T'\mid T,O)=0$. Conversely, $T'$ determines
$(T,O)$ except on the event $J=m$. This event is itself determined by
$T'$ and has probability $1/m$, so
$I(S';T,O\mid T')=I(S_{m+1};O^m)/m$. Consequently
\begin{equation}\label{eq:window}
 \frac{H(O^m\mid S_{m+1})}{m}=\underline h(T,T')\le h(O)
 \le\overline h(T,T')=\frac{H(O^m)}m.
\end{equation}
The bounds differ by at most $H(S)/m$, proving both variational
equalities.

\emph{Reduction of the test alphabet.}
Apply the same stochastic map separately to $T$ and $T'$ with
independent randomization, obtaining $C$ and $C'$. Then
$(S,T,C)\deq(S',T',C')$, and $(C,C')$ satisfies \eqref{eq:tests}.
We show that the lower bound decreases by at most
$\sigma=I(S;T\mid C)$ and the upper bound increases by at most
$\sigma$. Write
\begin{align*}
 \underline h(T,T')&=H(O\mid T)+H(S'\mid T,O,T')-H(S'\mid T'),\\
 \overline h(T,T')&=H(O,S'\mid T)-H(S'\mid T,O,T').
\end{align*}
Replacing $(T,T')$ by $(C,C')$ cannot decrease either of the first
two entropies in $\underline h$, by data processing. The last entropy
increases by exactly $\sigma$, since
\[
 H(S'\mid C')-H(S'\mid T')=H(S\mid C)-H(S\mid T)=\sigma.
\]
For $\overline h$, the subtracted entropy cannot decrease, and
\[
 H(O,S'\mid C)-H(O,S'\mid T)=I(O,S';T\mid C)
 \le I(S;T\mid C)=\sigma.
\]
The inequality follows from \eqref{eq:tests} and the construction of $C$.

It remains to choose the map. Given $T=t$, draw $\ell$ independent
samples from the posterior $p_t=P_{S\mid T=t}$ using fresh randomness
and retain their count vector $C$. It takes at most $N_\ell(s)$ values.
We claim that
\begin{equation}\label{eq:sampling}
 \sigma\le \E D\!\left(p_T\,\middle\|\,\frac{C+\mathbf 1}{\ell+s}\right)
         \le \eta_\ell(s).
\end{equation}
Indeed, $\sigma=\E D(p_T\Vert P_{S\mid C})$, and $P_{S\mid C}$
minimizes the average divergence over all reference distributions
depending only on $C$. For the second inequality, fix $t$ and a
cell of probability $p>0$ under $p_t$. Its count $M$ is binomial
with parameters $\ell,p$, so
\[
 \E\frac1{1+M}=\frac{1-(1-p)^{\ell+1}}{(\ell+1)p}.
\]
By Jensen's inequality,
$\E\log[p(\ell+s)/(M+1)]\le\log[(\ell+s)/(\ell+1)]$.
Multiply by $p$, sum over the cells and average over $t$ to obtain
\eqref{eq:sampling}.

Apply this map to the tests in \eqref{eq:window} and let $m$ tend
to infinity. The resulting tests all have at most $N_\ell(s)$ letters.
On a fixed alphabet the feasible joint laws form a compact set and
both objectives are continuous. Hence the extrema are attained and
satisfy \eqref{eq:hmm-bound}.
\end{IEEEproof}

\subsection{Deterministic Quantization}
For $\ell\ge1$, the estimate \eqref{eq:hmm-bound} also holds with
$N_\ell(s)$ and $\eta_\ell(s)$ replaced by
\[
 N=s(\ell+1)^{s-1},\qquad \eta=\frac{2(s-1)}{\ell^2\ln 2}.
\]
We quantize the posterior $p=p_t$ deterministically. Put $a_i=\sqrt{p_i}$
and let $r$ be the first index maximizing $a_i$. Retain $r$ and the
$s-1$ ratios $a_i/a_r$, $i\ne r$, each rounded up to a multiple
of $1/\ell$. The retained data $C$ take at most $N$ values.

Multiplying the rounded ratios by $a_r$ and keeping $v_r=a_r$ gives
a vector $v=a+e$ with $e_r=0$ and $0\le e_i\le1/\ell$. The reference
distribution $q_i=v_i^2/\|v\|_2^2$ depends only on $C$, since the
scale factor $a_r$ cancels. Using $x-x^2/2\le\ln(1+x)\le x$ for
$x\ge0$, we obtain
\begin{align*}
 (\ln 2)D(p\Vert q)
 &=\ln\|v\|_2^2-2\sum_{a_i>0}p_i\ln(1+e_i/a_i)\\
 &\le 2\langle a,e\rangle+\|e\|_2^2
      -2\langle a,e\rangle+\|e\|_2^2\\
 &\le 2(s-1)/\ell^2.
\end{align*}
Thus $I(S;T\mid C)\le\E D(p_T\Vert q)\le\eta$, and the two loss
estimates in the proof of Theorem~\ref{thm:entropyrate} apply.
For fixed $s>1$, the bound on $I(S;T)-I(S;C)$ is of order
$N^{-2/(s-1)}$. This is the optimal worst-case exponent for degrading
a channel with $s$ inputs to $N$ outputs~\cite{KT}.

\subsection{Application to the Broadcast Channel}
Fix a \emph{forward law} $p(s)p(u)p(v)\,E(x,s'\mid s,u,v)\,W(y,z\mid x)$
with $S\deq S'$. Iterating it gives stationary processes with
observations $Y$, $(U,Y)$, $Z$ and $(V,Z)$, all with the same hidden
variable $S$. Since each of the input sequences $U^m$ and $V^m$ is
i.i.d., the two information rates are
\begin{equation}\label{eq:rates-h}
\begin{aligned}
 r_1&=H(U)+h(Y)-h(U,Y)=\lim_{m\to\infty}\frac{I(U^m;Y^m)}m,\\
 r_2&=H(V)+h(Z)-h(V,Z)=\lim_{m\to\infty}\frac{I(V^m;Z^m)}m.
\end{aligned}
\end{equation}
For a positive integer $s$, let $\C_s$ consist of all nonnegative
rate pairs satisfying $R_1\le r_1$ and $R_2\le r_2$ for some forward
law with $|\Sset|\le s$ and $|\mathcal U|,|\mathcal V|\le k$.
Pad these three alphabets with unused symbols to sizes $s,k,k$.

For each observation $O$, write $\underline h_\ell(O)$ and
$\overline h_\ell(O)$ for the extrema in
Theorem~\ref{thm:entropyrate}. Put
\begin{align*}
 r_{1,\ell}^-&=H(U)+\underline h_\ell(Y)-\overline h_\ell(U,Y),\\
 r_{1,\ell}^+&=H(U)+\overline h_\ell(Y)-\underline h_\ell(U,Y),
\end{align*}
and define $r_{2,\ell}^\pm$ by replacing $(U,Y)$ by $(V,Z)$. Then
\begin{equation}\label{eq:eval}
\begin{gathered}
 r_j-2\eta_\ell(s)\le r_{j,\ell}^-\le r_j\le r_{j,\ell}^+
        \le r_j+2\eta_\ell(s),\qquad j=1,2,\\
 \C(W)=\cl\bigcup_{s\ge1}\C_s.
\end{gathered}
\end{equation}
The first assertion follows by applying \eqref{eq:hmm-bound} twice.
For the second, repeat the induced $m$-letter channel independently,
drawing $S_1$ anew from $p_S$ in each block. Apply \eqref{eq:product}
with the independent inputs $U^m,V^m$ and let $m$ tend to infinity.
This proves $\C_s\subseteq\C(W)$. Conversely, by
Theorem~\ref{thm:main}, part~(i), it suffices to consider laws in $\mathcal P(W)$
with $|\mathcal U|=|\mathcal V|=k$. For the forward part of any such
law, Lemma~\ref{lem:charge} and \eqref{eq:rates-h} give
$I(U;Y,A')\le r_1$ and $I(V;Z,B')\le r_2$. Taking the closure
proves the reverse inclusion.

For each of the four observations, \eqref{eq:window} gives
$0\le H(O^m)-mh(O)\le H(S)$. Taking the difference of two such
remainders in each line of \eqref{eq:rates-h} yields
\begin{equation}\label{eq:blockcheck}
 \max\left\{\left|\frac{I(U^m;Y^m)}m-r_1\right|,
            \left|\frac{I(V^m;Z^m)}m-r_2\right|\right\}
       \le\frac{H(S)}m\le\frac{\log s}m.
\end{equation}
The forward laws on the padded alphabets form a compact set.
The finite-block expressions are continuous, so uniform convergence
gives continuity of the rates. In particular, $\C_s$ is compact.

For fixed $s$, replacing $r_j$ by $\max\{0,r_{j,\ell}^-\}$ in the
definition of $\C_s$ gives an inner approximation. Replacing $r_j$
by $r_{j,\ell}^+$ gives an outer approximation. By \eqref{eq:eval},
each is accurate to $\epsilon$ per coordinate whenever
\[
 \ell+1\ge\frac{s-1}{2^{\epsilon/2}-1}.
\]
Both approximations require a \emph{single} forward law for the two
receivers. Once this law is fixed, the four tests can be chosen
independently. For the inner approximation, the inequalities with
the four test values in place of the extrema must hold for \emph{some}
choice of tests. For the outer approximation, they must hold for
\emph{every} choice. These quantifiers follow from the directions
of optimization in Theorem~\ref{thm:entropyrate}.

For rational $W$ and fixed $s,\ell$, the feasible probability tables
form compact semialgebraic sets. Express the conditional entropies
as differences of joint entropies and use the uniform estimate
\[
 0\le -x\ln x-x\sum_{i=1}^N\frac{(1-x)^i}{i}
       \le\frac{1}{N+1},\qquad 0\le x\le1.
\]
For $x>0$ the upper bound follows by replacing $1/i$ by $1/(N+1)$
in the tail and summing the geometric series. At zero we use
$0\ln0=0$. Rational bounds on $\ln2$ then give rational polynomial
approximations to each rate expression. If the uniform error in
each expression is at most $\rho$, subtract $\rho$ from each
approximate lower bound before taking its positive part and add
$\rho$ to each approximate upper bound. The inclusions are preserved
and the error per coordinate is at most $2\eta_\ell(s)+2\rho$.

Choose $\ell$ first and then the polynomial degree to meet the
desired accuracy. For a rational rate pair and rational $\rho>0$,
membership in either approximation reduces to a first-order sentence
over the reals with rational coefficients and can therefore be
decided by quantifier elimination. We can thus approximate $\C_s$
arbitrarily closely, but the argument gives no bound on the
distance from $\C_s$ to $\C(W)$.

\subsection{An Example With a Fixed Encoder}
For a fixed forward law, the information rate $r_1$ in
\eqref{eq:rates-h} can strictly exceed $I(U;Y,A')$ for \emph{every}
compatible receiver recursion. Take $U$ to be a fair bit, $S'=U$,
$X=S\oplus U$ and $Y=X\oplus N$, where $N$ is independent Bernoulli
noise of parameter $0<p<1/2$. Take $V,Z$ constant. Stationarity
makes $S$ a fair bit. The map $(S_1,U^m)\mapsto(S_1,X^m)$ is
bijective, so the outputs are i.i.d.\ fair bits. Given $U^m$,
only the first input is random and it is still fair. Hence
\[
 I(U^m;Y^m)=(m-1)(1-\hbin(p)),\qquad r_1=1-\hbin(p)>0.
\]

Let $\pi_b$ be the column vector with entries
$\Pr\{A=a\mid S=b\}$ for $b=0,1$, and put
$D_y(a,a')=D(a\mid a',y)$. By stationarity, $\pi_b$ also gives
the distribution of $A'$ given $S'=b$. We average over the fair bit
$U=S'$ and subtract the equations for the two values of $S$ to get
\[
 \pi_0-\pi_1=\tfrac12(1-2p)(D_0-D_1)(\pi_0-\pi_1).
\]
Each $D_y$ is column stochastic, so the $\ell^1$ norm of the right
side is at most $(1-2p)\|\pi_0-\pi_1\|_1$. It follows that
$\pi_0=\pi_1$. By \eqref{eq:law}, $A'$ is then independent of
$(U,Y)$. Since $Y$ is independent of $U$, we have $I(U;Y,A')=0$.
The equality of regions in \eqref{eq:eval} uses the freedom to vary
the forward law.

\section{A Cardinality Lower Bound for the Blackwell Channel}\label{sec:bw-cardinality}
The Blackwell channel maps its three inputs deterministically to the
three output pairs in $\mathcal E=\{00,01,10\}$. The supporting line
with normal $(2,1)$ meets the capacity region at a single point.
No finite choice of the auxiliaries in Theorem~\ref{thm:main}
attains this point. The following bound quantifies the gap.

\begin{theorem}\phantomsection\label{thm:gap}
For the Blackwell channel,
\[
 C_*:=\max_{(R_1,R_2)\in\C(W)}(2R_1+R_2)=2\log(1+\sqrt2).
\]
For every distribution in $\mathcal P(W)$ and every nonnegative
pair $(R_1,R_2)$ satisfying \eqref{eq:capacity} under that distribution,
\begin{equation}\label{eq:state-gap}
 \delta:=C_*-2R_1-R_2>\frac{1}{256\bigl(I(S;B)+3\bigr)^2}.
\end{equation}
For every stationary forward law and every nonnegative pair satisfying
$R_j\le r_j$ for the information rates in \eqref{eq:rates-h},
the same inequality holds with $H(S)$ in place of $I(S;B)$.
Both inequalities hold for independent $U,V$ on arbitrary finite
alphabets. In particular, for $\C_s$ as defined in
Section~\ref{sec:eval},
\[
 C_*-\max_{(R_1,R_2)\in\C_s}(2R_1+R_2)
       \ge\frac{1}{256(\log s+3)^2}.
\]
\end{theorem}

Since $I(S;B)\le\min\{\log|\Sset|,\log|\mathcal B|\}$,
\eqref{eq:state-gap} gives
\[
 \min\{|\Sset|,|\mathcal B|\}>2^{1/(16\sqrt{\delta})-3}.
\]
Thus both cardinalities must tend to infinity as the supporting
line is approached. Interchanging the receivers gives the same
conclusion for $|\Sset|$ and $|\mathcal A|$ in direction $(1,2)$.
The proof exploits fluctuations in the number of positions at
which the first output leaves a choice for the second.

\begin{IEEEproof}
We first identify the supporting line.
Write $d(y)$ for the number of $z$ with $(y,z)\in\mathcal E$, so
$d(0)=2$ and $d(1)=1$. Put $T=1+\sqrt2$. For every achievable pair,
the individual and joint decoding bounds give $R_1\le H(Y)$ and
$R_1+R_2\le H(Y,Z)$ for a common law on $\mathcal E$. To see this,
apply Fano's inequality, use concavity of entropy and take a
convergent subsequence of the time-averaged output distributions.
By compactness and continuity, the bounds hold throughout $\C(W)$.
Consequently,
\begin{align*}
 2R_1+R_2&\le\max_{P_{YZ}\text{ on }\mathcal E}
           \{2H(Y)+H(Z\mid Y)\}\\
          &\le\max_{P_Y}\{2H(Y)+\E\log d(Y)\}\\
          &=2\log T.
\end{align*}
The last objective equals $2\log T-2D(P_Y\Vert Q_Y)$ for
$Q_Y(y)=\sqrt{d(y)}/T$. Equality requires $P_Y=Q_Y$ and, for each
$y$, a uniform conditional distribution $Q_{Z\mid Y}(\cdot\mid y)$
on the $d(y)$ admissible values of $z$. With $Q$ so defined, the
deterministic-channel capacity theorem~\cite{Marton,Pinsker} gives
achievability of $(H_Q(Y),H_Q(Z\mid Y))$. This is the unique
maximizing pair, since the individual and joint bounds must both be
tight. We will use
\begin{equation}\label{eq:edge}
 Q_Y(y)Q_{YZ}(y,z)=T^{-2}\qquad ((y,z)\in\mathcal E).
\end{equation}

Fix a law and a rate pair as in the theorem. Put $a=I(S;B)$ for
\eqref{eq:capacity} and $a=H(S)$ for \eqref{eq:rates-h}. For the
induced channel we claim that, for every $n\ge1$,
\[
 H(Y^n\mid V^n)\ge nR_1,\qquad I(V^n;Z^n)\ge nR_2-a.
\]
The second inequality follows from \eqref{eq:charge2} or
\eqref{eq:blockcheck}. For the first receiver, the corresponding
bound is $I(U^n;Y^n)\ge nR_1-H(S)$, where we have used
$I(S;A)\le H(S)$ in \eqref{eq:charge}. To remove the boundary term,
keep $n$ fixed and apply this bound at length $mn$. Since the two
input streams are independent,
\begin{align*}
 mnR_1-H(S)&\le I(U^{mn};Y^{mn})\\
            &\le I(U^{mn};Y^{mn}\mid V^{mn})\\
            &\le H(Y^{mn}\mid V^{mn})\\
            &\le mH(Y^n\mid V^n).
\end{align*}
For the last step, split the word into $m$ consecutive blocks of
length $n$ and use subadditivity of conditional entropy. Each block
starts with $S\sim p_S$ and uses the same transition kernel, so
each contributes the same conditional entropy. Dividing by $m$ and
letting $m\to\infty$ proves the claim. The two inequalities give
\begin{equation}\label{eq:budget}
 nC_*-2H(Y^n\mid V^n)-I(V^n;Z^n)\le n\delta+a.
\end{equation}

We use \eqref{eq:budget} to bound the mean absolute error in
estimating the number of zeros in $Y^n$ from $(V^n,Z^n)$. Under
the reference law introduced below, this count typically fluctuates
on the scale of $\sqrt n$ even when $(V^n,Z^n)$ is given.

For the rest of the proof write $V,Y,Z$ for words of length $n$
and $P$ for their joint law. Define
\begin{align*}
 \bar P&=Q_{YZ}^{\otimes n}P_{V\mid Z},\\
 A_n&=D(P_{VY}\Vert P_V Q_Y^{\otimes n}),\\
 B_n&=D(P\Vert\bar P),
\end{align*}
where $P_{V\mid Z}(\cdot\mid z)=P_V$ if $P_Z(z)=0$. Expanding gives
\begin{align*}
 A_n&=\E_P[-\log Q_Y^{\otimes n}(Y)]-H(Y\mid V),\\
 B_n&=\E_P[-\log Q_{YZ}^{\otimes n}(Y,Z)]-H(Z)-H(Y\mid Z,V).
\end{align*}
Since $(Y,Z)\in\mathcal E^n$ almost surely, the two cross entropies
sum to $nC_*$ by \eqref{eq:edge}. Using the chain rule for
$H(Y,Z\mid V)$, we obtain
\begin{align*}
 A_n+B_n+H(Z\mid Y,V)
   &=nC_*-2H(Y\mid V)-I(V;Z)\\
   &\le n\delta+a
\end{align*}
by \eqref{eq:budget}. For the two divergences alone we can again
remove the boundary term. By stationarity the cross entropies add
over consecutive blocks of length $n$, and each entropy subtracted
in the expansions is subadditive. Thus $A_{mn}\ge mA_n$ and
$B_{mn}\ge mB_n$. Applying \eqref{eq:budget} at length $mn$ gives
\[
 m(A_n+B_n)\le A_{mn}+B_{mn}\le mn\delta+a.
\]
Divide by $m$ and let $m\to\infty$ to obtain $A_n+B_n\le n\delta$.

The special feature of the Blackwell channel is that
$-\log Q_{Z\mid Y}^{\otimes n}(Z\mid Y)$ is an integer.
Let $L$ count the zeros in $Y$ and put
$J=\log[P_{V\mid Z}(V\mid Z)/P_V(V)]$. This ratio is positive
and finite almost surely under both $P$ and $\bar P$.
On every allowed pair $L=-\log Q_{Z\mid Y}^{\otimes n}(Z\mid Y)$.
Cancellation gives, $P$-almost surely,
\begin{align*}
 L-J&=\log\frac{P(V,Y,Z)}{\bar P(V,Y,Z)}
     -\log\frac{P_{VY}(V,Y)}{P_V(V)Q_Y^{\otimes n}(Y)}\\
 &\quad{}-\log P_{Z\mid Y,V}(Z\mid Y,V).
\end{align*}
The negative part of a log likelihood ratio, averaged under its
numerator law, is at most $1/(e\ln 2)$ since
$-x\log x\le1/(e\ln 2)$ on $[0,1]$. Hence the expected absolute
values of the two log likelihood ratios sum to at most
$A_n+B_n+4/(e\ln 2)$. The last term contributes $H(Z\mid Y,V)$.
Together with \eqref{eq:budget} this gives
\begin{equation}\label{eq:upper-J}
 \E_P|L-J|\le n\delta+a+4/(e\ln 2).
\end{equation}

Under $\bar P$, the largest atom of the conditional law of $L$
given $(V,Z)$ has mean $O(n^{-1/2})$. Indeed, given $(V,Z)$,
$Y$ has law $Q_{Y\mid Z}^{\otimes n}(\cdot\mid Z)$.
If $Z$ has $K$ zeros, then $L$ has law
$n-K+\operatorname{Bin}(K,\rho)$ with $\rho=\sqrt2-1$.
Marginally, $K\sim\operatorname{Bin}(n,1/\sqrt2)$. Generate each of the
$K$ Bernoulli trials by tossing a fair coin with probability $2\rho$
and returning zero otherwise, independently across coordinates.
Let $R$ count the actual coin tosses. Then
$R\sim\operatorname{Bin}(n,p)$ with $p=2-\sqrt2$. Given $V,Z$ and
the set of tosses, $L$ is a translate of $\operatorname{Bin}(R,1/2)$.

The largest atom $w_r$ of $\operatorname{Bin}(r,1/2)$ satisfies
$w_r\le1/\sqrt{r+1}$. This follows by induction from $w_0=1$ and
$w_{2j+1}=w_{2j+2}=w_{2j}(2j+1)/(2j+2)$. The largest atom of a
mixture is at most the average of the component maxima. Therefore
\begin{equation}\label{eq:atom}
\begin{aligned}
 \E_{\bar P}\max_\ell \bar P(L=\ell\mid V,Z)
 &\le \E_{\bar P}(R+1)^{-1/2}\\
 &\le \frac1{\sqrt{(n+1)p}},
\end{aligned}
\end{equation}
by Cauchy--Schwarz and the binomial identity used in \eqref{eq:sampling}.

It remains to compare $P$ with $\bar P$.
Set $h=a+3$. For every real $t$,
$\sum_{\ell\in\mathbb Z}\exp(-|\ell-t|/h)\le1+2h$.
Indeed, integrate the bound $1+2u$ on the number of integers within
$u$ of $t$ against $e^{-u/h}\,du/h$ over $u\ge0$. Since $J$ is
fixed given $(V,Z)$, conditioning on this pair and using
\eqref{eq:atom} gives
\[
 Z_h:=\E_{\bar P}\exp(-|L-J|/h)\le\frac{1+2h}{\sqrt{(n+1)p}}.
\]
Nonnegativity of divergence from $P$ to the distribution proportional
to $\exp(-|L-J|/h)\bar P$ gives
$-\ln Z_h\le(\ln2)B_n+\E_P|L-J|/h$. Combining this with
$B_n\le n\delta$ and \eqref{eq:upper-J} yields
\[
 \sqrt{(n+1)p}
 \le(1+2h)\,2^{n\delta}
       \exp\left(\frac{a+n\delta+4/(e\ln2)}h\right).
\]
Suppose $\delta\le1/(256h^2)$ and take $n=\lfloor90h^2\rfloor$.
Then $n+1>90h^2$ and $n\delta\le90/256<0.36$. Since
$1+2h\le2h\exp(1/(2h))$ and $1/2+0.36+4/(e\ln2)<3$, we obtain
\[
 \sqrt{90(2-\sqrt2)}<2e\,2^{0.36}.
\]
The left side exceeds $7.25$ and the right side is below $7$, a
contradiction. This proves both forms of \eqref{eq:state-gap}.
The bound for $\C_s$ follows from $H(S)\le\log s$ and compactness
of $\C_s$.
\end{IEEEproof}

\section{An Existential Characterization of the Closed Region}\label{sec:logic}
A boundary point of $\C(W)$ need not belong to any one of the
rectangles in Theorem~\ref{thm:main}. Can a single joint distribution
nevertheless certify membership in the closed region? We consider
this question in the linear entropy hierarchy of
Li~\cite[Definition~13 and Sec.~VIII]{Li}.

In this section only, discrete random variables may have countable
support. They have finite entropy and are defined on a common atomless
probability space. The atoms of the language are homogeneous linear
entropy inequalities with rational coefficients and comparisons of
conditional distributions up to relabeling. We write an equality for
the conjunction of two opposite inequalities. A formula in $\Delta_0^H$
is equivalent to a finite Boolean combination of atoms. A formula in
$\Sigma_1^H$ is equivalent to such a combination preceded by a single
block of existential quantifiers over random variables.

The five free variables comprise a finite reference triple
$(X_0,Y_0,Z_0)$ and two rate variables $M_1,M_2$. We require that
$X_0$ have full support on $\X$ and that $P_{Y_0 Z_0\mid X_0}=W$.
Put $r_i=H(M_i)$. The input prior is otherwise arbitrary, and we
impose no independence conditions on the free variables.

\begin{theorem}\phantomsection\label{thm:logic}
There is a single $\Sigma_1^H$ formula in the five free variables
$X_0,Y_0,Z_0,M_1,M_2$ that holds if and only if $(r_1,r_2)\in\C(W)$,
for every finite two-receiver broadcast channel $W$ and every joint
law of the free variables as above. The formula uses $24$ existentially
quantified variables, $39$ homogeneous linear entropy equalities with
integer coefficients and three comparisons of conditional distributions,
each with a scalar input and a scalar output.
No $\Delta_0^H$ formula characterizes membership even when the
channel is the Blackwell channel and the reference input law
is fixed at $(1/2,1/4,1/4)$ on $00,01,10$, respectively.
\end{theorem}

We first show how to match two tuples up to relabeling on one value
of a selector. Two comparisons of conditional distributions then
suffice to impose the channel law and stationarity. A third comparison
can involve countably many rows. We use it to force the entropy of a
correction variable to be arbitrarily small along a sequence of rows,
thereby including the boundary. We prove the impossibility of a
quantifier-free formula at the end of the section.

\subsection{Comparison of Conditional Distributions}
Li allows a tuple of conditioning variables. Our construction uses
only one conditioning variable in each comparison.
For random variables $F_1,G_1,F_2,G_2$, write
$(F_1\mid G_1)\preceq(F_2\mid G_2)$ for Li's conditional-law comparison
up to relabeling. There must be injections $\phi$ of the support of
$G_1$ into that of $G_2$ and $\psi$ of the support of $F_1$ into that
of $F_2$ such that for every supported value $t$ of $G_1$,
\[
 P_{\psi(F_1)\mid G_1=t}=P_{F_2\mid G_2=\phi(t)}.
\]
The same output injection must work for every row. The right table
may have additional rows, as allowed by the one-sided condition
in~\cite[Proposition~7]{Li}. The injections specify the meaning of
the atom and require no quantifiers in the formula.

Let $O_*$ and $O_{\dagger}$ be constant random variables. The
comparison $(O_*\mid O_{\dagger})\preceq(L\mid C)$ holds precisely
when $L$ is constant given $C=c$ for some $c$ of positive
probability. For tuples $D=(D_i)$ and
$T=(T_i)$ of the same length, abbreviate by $\mathsf{Match}(D,T;L,C)$
the conjunction below, where the second line is imposed for every
$i$.
\begin{equation}\label{eq:match}
\begin{gathered}
 (O_*\mid O_{\dagger})\preceq(L\mid C),\\
 H(D_i\mid T_i,L,C)=H(T_i\mid D_i,L,C)=0.
\end{gathered}
\end{equation}
On a branch $C=c$ where $L$ is constant, each $D_i$ determines $T_i$
and conversely. Thus componentwise bijections identify the joint
laws of $D$ and $T$ on that branch. On every other branch we can
satisfy the entropy equalities simply by storing both tuples in $L$.

\subsection{Channel Law and Stationarity}
Write $D_{\rm ch}=(X,Y,Z)$ and $T_0=(X_0,Y_0,Z_0)$. Impose
\begin{equation}\label{eq:channelmatch}
\begin{gathered}
 \mathsf{Match}(D_{\rm ch},T_0;L,C),\\
 I(C;Y_0,Z_0\mid X_0)=I(C;D_{\rm ch})=0.
\end{gathered}
\end{equation}
At a value of $C$ where $L$ is constant, $D_{\rm ch}$ has its
unconditional law. There $T_0$ uses $W$ with a possibly different input
prior. Thus \eqref{eq:channelmatch} enforces the prescribed channel on
all used inputs up to separate relabelings.

For $T=(S,A,B)$ and $T'=(S',A',B')$ take a new triple $D_{\rm st}$
and a variable $N$. Use the same $L,C$ as above. With $Q$ an auxiliary
variable, impose
\begin{equation}\label{eq:statmatch}
\begin{gathered}
 I(C;T,T',Q)=I(D_{\rm st};C\mid Q)=0,\\
 \mathsf{Match}(D_{\rm st},T;L,C),\\
 \mathsf{Match}(D_{\rm st},T';N,C).
\end{gathered}
\end{equation}
Choose supported values $c_L,c_N$ of $C$ on which $L,N$, respectively, are
constant. By the first independence condition both values occur
at every supported $q$, and conditioning further on either value
does not change the law of $(T,T')$ given $Q=q$. The second condition
gives the same invariance for $D_{\rm st}$. Consequently the bijections
on $C=c_L$ identify the law of $T$ given $Q=q$ with that of
$D_{\rm st}$ given $Q=q$, and those on $C=c_N$ do the same for $T'$.
The bijections are fixed across $q$. Under these identifications,
$(S,A,B)\mid Q=q\deq(S',A',B')\mid Q=q$.

Conversely, suppose we are given a joint law with this conditional
stationarity and marginal $p(x)W(y,z\mid x)$ for $D_{\rm ch}$.
Full support and finiteness allow us to choose $0<\lambda<1$ with
$\lambda p(x)\le P_{X_0}(x)$ for every $x$.
Given the free variables, draw a bit $C$ using only $X_0$, with
$\Pr(C=1\mid X_0=x)=\lambda p(x)/P_{X_0}(x)$. Then $\Pr(C=1)=\lambda$
and the law of $T_0$ given $C=1$ is $pW$. Set $D_{\rm ch}=T_0$
if $C=1$ and draw $D_{\rm ch}$ afresh from $pW$ if $C=0$, so that
$D_{\rm ch}$ is independent of $C$. Draw the remaining variables
according to the given conditional law knowing only $D_{\rm ch}$.
This keeps $(T,T',Q)$ independent of $C$.

Take $D_{\rm st}=T$ on $C=1$ and $D_{\rm st}=T'$ on $C=0$.
By conditional stationarity, $D_{\rm st}$ is independent of $C$
given $Q$. On $C=1$ keep $L$ constant and store $(D_{\rm st},T')$
in $N$. On $C=0$ keep $N$ constant and store
$(D_{\rm ch},T_0,D_{\rm st},T)$ in $L$. The five free variables
are unchanged. All the required extensions can be realized by
partitioning each positive level set of their joint tuple on the
atomless space.

\subsection{Including the Boundary}
In row $q$, the auxiliary variable $J$ supplies the information
missing at the two receivers. To make $H(J\mid Q=q)$ arbitrarily
small along a sequence of rows, we use a single comparison.
We index the rows on the left by $Q^\sharp$, a relabeling of
$Q$. Thus we require $H(Q^\sharp\mid Q)=H(Q\mid Q^\sharp)=0$
and impose
\begin{equation}\label{eq:tail}
\begin{gathered}
 I(R;J\mid Q)=0,\quad H(P\mid J,R)=H(J,R\mid P)=0,\\
 (R\mid Q^\sharp)\preceq(P\mid Q).
\end{gathered}
\end{equation}
Write $e(q)=H(J\mid Q=q)$ and $b(q)=H(R\mid Q=q)$. Both are finite
at every supported $q$. The row injection induces a map $\tau$
of the support of $Q$ into itself. Even if $Q^\sharp=Q$, row $q$
may be matched to a different row $\tau(q)$. Since the output
injection preserves entropy,
\[
 b(q)=H(P\mid Q=\tau(q))=e(\tau(q))+b(\tau(q)),
\]
where the second equality follows from the first line of
\eqref{eq:tail}. Iteration gives
\begin{equation}\label{eq:tail-inf}
 \sum_{i=1}^m e(\tau^i(q))\le b(q),\qquad
              \inf_{q:\,P_Q(q)>0}e(q)=0 .
\end{equation}
Indeed, a strictly positive lower bound on $e$ would make the sum
grow without bound.

\subsection{Proof of the Existential Characterization}
Take the conjunction of \eqref{eq:channelmatch}, \eqref{eq:statmatch}
and \eqref{eq:tail}, sharing $C,L$ as above. Require
\begin{gather*}
 H(O_*)=H(O_{\dagger})=H(Q^\sharp\mid Q)=H(Q\mid Q^\sharp)=0,\\
 H(U)=H(M_1),\quad H(V)=H(M_2),\\
 I(U;V)=I(U,V;S,Q)=0.
\end{gather*}
Complete the formula by requiring
\begin{equation}\label{eq:logic-law}
\begin{aligned}
 I(Y,Z;Q,S,U,V,S'\mid X)&=0,\\
 I(A',B';S,U,V,X,Y,Z\mid S',Q)&=0,\\
 I(A;S,U,V,S',X,Z,B'\mid A',Y,Q)&=0,\\
 I(B;S,U,V,S',X,Y,A',A\mid B',Z,Q)&=0,\\
 H(U\mid Y,A',Q,J)=H(V\mid Z,B',Q,J)&=0 .
\end{aligned}
\end{equation}
Quantify existentially over the eleven variables of \eqref{eq:law},
the variables $Q,J$, the two constants $O_*,O_{\dagger}$, the selector
$C$, the markers $L,N$, the three components of $D_{\rm st}$ and
the variables $Q^\sharp,P,R$. This gives $24$ variables in one block.
The first scalar comparison in \eqref{eq:match}
is shared by the two uses of $L$, so there are just three distinct
comparisons, for $L$, $N$ and the tail in \eqref{eq:tail}.
There are $18$ functional-dependence equalities in the three
instances of \eqref{eq:match}, four independence conditions in
\eqref{eq:channelmatch}--\eqref{eq:statmatch}, three entropy equalities
in \eqref{eq:tail}, eight in the display preceding \eqref{eq:logic-law}
and six in \eqref{eq:logic-law}. Expanding conditional entropies and
mutual informations gives $39$ homogeneous linear equalities with
integer coefficients.

\emph{Sufficiency.}
Use \eqref{eq:channelmatch} to relabel the supported values of
$X,Y,Z$ and \eqref{eq:statmatch} to identify the alphabets of the two
auxiliary triples. Fix a supported $q$. Under the law given $Q=q$,
stationarity holds and the first line of \eqref{eq:logic-law}
gives $W$ as the conditional law of $(Y,Z)$ given $X,S,U,V,S'$.
The chain rule and the next three lines therefore give
\eqref{eq:law} at $Q=q$, with the same $p_U,p_V$ in every row by
$I(U;V)=I(U,V;S,Q)=0$. The last line implies
$H(U\mid Y,A',Q=q)\le e(q)$ and likewise for $V$. Hence
\begin{align*}
 I(U;Y,A'\mid Q=q)&\ge r_1-e(q),\\
 I(V;Z,B'\mid Q=q)&\ge r_2-e(q).
\end{align*}
The proof of Lemma~\ref{lem:charge} applies to the countable
auxiliaries in this row. The forward and backward recursions use only
finitely many draws for each block length $m$, and all the entropies
in the proof are finite. To apply the finite-alphabet coding argument
of Section~\ref{sec:main}, map each of $U^m,V^m$ outside a finite set
to an erasure symbol, with erasure probability at most $\beta$ for
each word. Denote the resulting independent variables by
$\widetilde U,\widetilde V$. Use the conditional law of $X^m$ given
$(\widetilde U,\widetilde V)$ as the encoder. This preserves the
joint law of the two new variables and the channel outputs. At the
first receiver the loss is
\[
 I(U^m;Y^m)-I(\widetilde U;Y^m)
 =I(U^m;Y^m\mid\widetilde U)\le \beta m\log|\mathcal Y|,
\]
since the conditional mutual information vanishes on every unerased
value. The loss at the second receiver is at most
$\beta m\log|\mathcal Z|$. Let $\beta$ decrease to zero at fixed $m$
and then let $m$ tend to infinity. The terminal terms in
\eqref{eq:charge}--\eqref{eq:charge2} divided by $m$ vanish, so
$((r_1-e(q))_+,(r_2-e(q))_+)\in\C(W)$.
Equation~\eqref{eq:tail-inf} and closedness give $(r_1,r_2)\in\C(W)$.

\emph{Necessity.}
Choose independent $U,V$ on $\X$ with $H(U)=r_1$ and $H(V)=r_2$,
as in the remark following Lemma~\ref{lem:source}.
For every integer $q\ge1$ apply Lemma~\ref{lem:source} with
$\epsilon_q=2^{-q-2}$ and these same source laws. In this row let
$J=*$ when both estimates succeed and $J=(U,V)$ if either fails,
where $*$ is a distinct symbol. This enforces the last line of
\eqref{eq:logic-law}, with
\begin{align*}
 \Pr\{J\ne *\mid Q=q\}&\le \epsilon_q,\\
 e(q)&\le \hbin(\epsilon_q)+2\epsilon_q\log k.
\end{align*}
Both upper bounds are summable over $q$.

Give row $q$ a probability proportional to $2^{-q}/(1+m_q)$, where
$m_q$ is the logarithm of the joint support size of that row's finite
construction. The row index $Q$ has finite entropy by its exponential
tail, and $\E m_Q<\infty$. Tag the labels of $S,A,B$ and their primed
counterparts with $q$, using the same tags for both triples.
This preserves stationarity within each row. All these variables
have finite entropy. In every row $(U,V)$ is independent of $S$
and has the same product law. Hence $(U,V)$ is independent of
$(S,Q)$. The mixture retains the channel law $W$, so the construction
following \eqref{eq:statmatch} supplies all the matching variables
while keeping the five free variables fixed.

To verify \eqref{eq:tail}, set $Q^\sharp=Q$ and take independent $J_i^*$ of laws
$P_{J\mid Q=i}$, independent of the previously given variables. Set
\[
 R=(q,J_{q+1}^*,J_{q+2}^*,\ldots)\ \text{on }Q=q,\qquad P=(J,R).
\]
By the Borel--Cantelli lemma, almost surely only finitely many
entries differ from $*$. Thus $R$ takes values in a countable set.
Its entropy is bounded by $H(Q)+\sum_i e(i)<\infty$. Indeed, prefix
self-information increases to the self-information of the whole
sequence on its countable support, so monotone convergence applies.
The row map $q\mapsto q+1$ and the output injection
\[
 (q,j_{q+1},j_{q+2},\ldots)
   \longmapsto \big(j_{q+1},(q+1,j_{q+2},j_{q+3},\ldots)\big)
\]
realize \eqref{eq:tail}. The first symbol on the right has exactly
the law of $J$ in row $q+1$ and is independent of the remaining tail.
This proves the existential assertion, including points for which no
finite stationary law attains both rates.

\subsection{Impossibility at Level Zero}
To finish the proof of Theorem~\ref{thm:logic}, fix any full-support
input prior on the Blackwell channel and keep the resulting reference
triple fixed. Take $M_1,M_2$ to be independent Bernoulli variables
with parameters $a,b\in(0,1/2)$, independent of the reference triple.
Write $r=\hbin(a)$ and $s=\hbin(b)$.

For $1/3<a<1/2$ the largest second rate at first rate $r$ is $1-a$.
Indeed, as in the proof of Theorem~\ref{thm:gap}, the individual and
joint decoding bounds give, for some $q=\Pr\{Y=1\}$,
\[
 r\le\hbin(q),\qquad r+s\le\hbin(q)+1-q .
\]
Thus $q\ge a$, and $\hbin(q)+1-q$ decreases for $q>1/3$.
The law assigning masses $a,(1-a)/2,(1-a)/2$ to $10,00,01$,
respectively, attains $(H(Y),H(Z\mid Y))=(r,1-a)$ by the
deterministic-channel capacity theorem~\cite{Marton,Pinsker}.
The boundary arc $s=1-a$ is strictly concave as a function of $r$,
since its slope $-1/\hbin'(a)$ is strictly decreasing.

Fix any finite Boolean combination of atoms. On this family every
joint entropy of the free variables is affine in $(r,s)$. Each
nonconstant entropy inequality can therefore change truth only
on a line. All supports are fixed and finite.
For each of finitely many candidate relabelings, a conditional-law
comparison reduces to a conjunction of polynomial equalities in $a,b$
after clearing positive denominators. Its truth can change only on the
zero sets of finitely many nonzero polynomials.

No such polynomial vanishes on a subarc of $a=1-\hbin(b)$. Otherwise,
by real analyticity $P(1-\hbin(b),b)=0$ for all $0<b<1/2$. In the
nonzero polynomial $P(1-x,b)$ take a monomial of least total degree,
breaking ties by the largest exponent of $x$. At $x=\hbin(b)\sim
b\ln(1/b)/\ln 2$ it dominates all the others as $b\downarrow0$, a
contradiction. Thus on any compact interior subarc each nontrivial
polynomial has only finitely many zeros, as does each entropy line.
Choose a point on the arc outside this finite exceptional set.
All the atoms in the formula have constant truth values in a
neighborhood of that point. Increasing $b$ slightly preserves those
truth values and takes the rate pair outside the capacity region.
This proves the separation from $\Delta_0^H$.\hfill\IEEEQED

For finite broadcast channels, Theorem~\ref{thm:logic} answers
Li's question~\cite[Sec.~VIII]{Li} with one case left open.
A uniform definition of membership requires at least one quantifier
block, and a single existential block suffices. It remains open
whether membership also admits a purely universal definition in
$\Pi_1^H$, which would put it in
$\Delta_1^H=\Sigma_1^H\cap\Pi_1^H$ on the domain considered here.

The quantifier bound alone gives no decision procedure. In our
formula a single comparison may involve countably many rows.
More generally, Li~\cite[Proposition~14]{Li} showed that no algorithm
decides the truth of every $\Sigma_1^H$ formula with a single free
variable fixed to a fair bit. This general result leaves the
computational status of the particular formula here open.

\section{A Characterization by Entropy Vectors}\label{sec:cone}
We now fix $W$ and return to finite random variables. Let $\Gamma_d^*$
be the entropic region of $d$ such variables with unrestricted alphabet
sizes. Each point specifies $2^d-1$ joint entropies. Yan, Yeung and
Zhang~\cite{YYZ} characterized the achievable rate region of acyclic
multisource multisink networks in terms of entropy functions. For the
broadcast channel we encode $W$ in the constants of a finite system
of affine equalities with real coefficients. For general results on
affine constraints over the entropic region, see~\cite{Li22}.

\begin{theorem}\phantomsection\label{thm:cone}
Let $N$ count the positive entries of $W$. There is an explicit affine
slice $\mathcal E_W$ of $\Gamma_d^*$, with $d\le 3\lceil\log_2 N\rceil+50$, such that
\[
 \C(W)=\cl\{r\in\mathbb R_+^2:
             \exists\,h\in\mathcal E_W,\quad r\le L(h)\}.
\]
The linear map $L$ reads off $I(U;Y,A')$ and $I(V;Z,B')$, and
$r\le L(h)$ is coordinatewise. Only affine equalities on entropy
coordinates are needed to define the slice. The closure is taken
after slicing and projection.
\end{theorem}

\begin{IEEEproof}
We express the conditions of Theorem~\ref{thm:main} as affine
equalities among joint entropies, allowing arbitrary finite alphabets
for $U$ and $V$. We impose independence by setting mutual information
to zero and functional dependence by setting conditional entropy to zero.

\emph{Uniformity and cardinality constraints.}
We use the uniformity construction of Zhang and Yeung~\cite{ZY}.
To make a variable $K$ uniform, take two additional variables such that
the triple is pairwise independent and each variable is determined by
the other two. If $(a,b,c)$ has positive probability, then
$p(a,b,c)=p(a)p(b)=p(a)p(c)=p(b)p(c)$, so $p(a)=p(b)=p(c)$.
Since every pair of support points occurs, all three variables are
uniform on supports of the same size. Conversely, independent
uniform residues and their sum give such a triple.
Conditioning the constraints on $C$ gives conditional uniformity at
each value of $C$, possibly with different sizes.

To impose $|\supp T|\le n_0$, take a uniform $K$ with
$H(K)=\log n_0$ and an additional variable $L_T$ with
$I(T;L_T)=H(T\mid K,L_T)=0$. At any supported value of $L_T$ every
value in the support of $T$ is possible and is determined by $K$.
Conversely take $K$ independent of $T$ and let $L_T$ be $K$ plus
an injective label for $T$, modulo $n_0$.

\emph{Specifying the channel.}
We first represent the reference triple $T_0=(X_0,Y_0,Z_0)$ of
prescribed law $\pi(x,y,z)=W(y,z\mid x)/k$ up to separate bijections.
Reconstruction from binary partitions is studied in~\cite{TCG}. Here
one extra fair bit lets us read probabilities directly as conditional
entropies.

Label the support of each coordinate $R$ of $T_0$ injectively with
$\lceil\log_2 N\rceil$ bits, padding with zeros if necessary.
There are $m=3\lceil\log_2 N\rceil$ bit positions in the three
labels together.
Let $b_j$ denote target bit $j$ and $R(j)$ its coordinate. Require
$H(R)=H_\pi(R)$ for each coordinate. Take a fair bit $B_0$ independent
of $T_0$, using the uniformity triple with $H(B_0)=1$. Introduce
$m$ variables $M_1,\ldots,M_m$ and write $M_J=(M_j)_{j\in J}$.
For nonempty $J\subseteq[m]$, let $c_J$ be the probability under
$\pi$ that at least one of the target bits indexed by $J$ equals
one. Impose
\begin{equation}\label{eq:masks}
\begin{aligned}
 H(M_j\mid R(j),B_0)&=0 &&(j\in[m]),\\
 H(M_J\mid T_0)&=c_J &&(\varnothing\ne J\subseteq[m]).
\end{aligned}
\end{equation}

For each value of $R(j)$ the map from $B_0$ to $M_j$ is constant or
injective. Define its bit to be zero or one accordingly. These bits
are functions of their respective coordinates. Given $T_0$, a tuple
of the $M_j$ has entropy one if any selected bit is one, and entropy
zero otherwise. Hence \eqref{eq:masks} gives the probability that
all bits in any specified subset are zero. Inclusion--exclusion
recovers their full joint law. For each coordinate the resulting bit
string has entropy $H_\pi(R)=H(R)$, so it determines $R$ on its support.
This identifies the triple up to componentwise bijections. Conversely,
with the target triple, use $M_j=B_0 b_j$. The argument also covers
constant coordinates, including the case $N=1$ of empty labels.

\emph{Selecting between two tuples.}
Let $T$ comprise the eleven variables in \eqref{eq:law} and the three
reference coordinates. Choose two individually
uniform $K_1,K_2$ with $H(T\mid K_1,K_2)=0$. For existence use an
independent uniform pad on a sufficiently large cyclic group and add
an injective label of $T$ to obtain the second pad.
Fix $0<\alpha<1/2$ so that, for all positive integers $p,q,p',q'$,
\[
 \alpha\log(p/q)=(1-\alpha)\log(p'/q')
 \quad\Longrightarrow\quad p=q,\quad p'=q'.
\]
Each quadruple with $p\ne q$ or $p'\ne q'$ rules out at most one
value of $\alpha$, and there are only countably many such quadruples.
The same property holds for $1-\alpha$ by interchanging the ratios.

For an explicit choice, start with $[1/4,1/3]$ and enumerate these
nontrivial quadruples in order of increasing sum, breaking ties
lexicographically. At each step consider the affine function
\[
 t\log(p/q)-(1-t)\log(p'/q').
\]
It has at most one zero, so on at least one of the two closed outer
thirds of the current interval it has the same strict sign at both
endpoints. Keep the leftmost third with this property. The signs at
rational endpoints can be determined by comparing integer powers.
The nested intervals shrink to a single admissible $\alpha$.

Take a binary $C$ independent of $(K_1,K_2)$ with $H(C)=\hbin(\alpha)$.
We enforce $|\supp C|\le2$ by the cardinality construction above.
Write $\alpha_+=\alpha$, $\alpha_-=1-\alpha$ for its two probabilities.

For $j=1,2$ and each sign $a$, choose $G_{ja}$ uniform conditional
on $C$, using the triple construction above, and impose
\[
 H(G_{ja}\mid K_j,C)=0,\qquad H(G_{ja}\mid C)=\alpha_a H(K_j\mid C).
\]
If $n$ is the size of $K_j$ and $m_1,m_0$ the sizes of $G_{ja}$
on branch $a$ and the other branch, respectively, the last constraint
reads
\[
 \alpha_a\log(n/m_1)=(1-\alpha_a)\log m_0.
\]
Our choice of $\alpha$ forces both logarithms to vanish. Thus $G_{ja}$
is injective in $K_j$ on its designated branch and constant elsewhere.
Conversely taking those two maps satisfies all requirements.

Apply the next step to the six ordered pairs $(R_+,R_-)$
\begin{gather*}
 (S,S'),\quad (A,A'),\quad (B,B'),\\
 (X,X_0),\quad (Y,Y_0),\quad (Z,Z_0).
\end{gather*}
For each pair introduce one variable $D_R$ and impose
\begin{gather*}
 H(D_R\mid R_a,G_{1,-a},G_{2,-a},C)=0\quad(a=+,-),\\
 H(D_R\mid C)=\alpha H(R_+\mid C)+(1-\alpha)H(R_-\mid C).
\end{gather*}
On branch $a$ the two variables indexed by $-a$ are constant.
Consequently $D_R$ is a function of $R_a$ there. Since $C$ is independent
of the two pads and thus of $T$, the second equality attains the
upper bound on entropy on both branches. Each function must therefore
be injective on its support. Conversely we can set $D_R$ to any injective
label of $R_a$ on branch $a$. On the other branch the two variables
indexed by $-a$ recover the pads, hence $T$, so the first equality
still holds.

\emph{Completion of the construction.} Require
\begin{gather*}
 I(D_S,D_A,D_B;C)=0,\qquad |\supp D_X|\le k,\\
 I(D_Y,D_Z;C\mid D_X)=0.
\end{gather*}
Use the cardinality construction above for the support bound.
The first equality identifies the joint laws of $(S,A,B)$ and
$(S',A',B')$ after the componentwise relabelings. On the reference
branch $D_X$ already takes $k$ distinct values. Hence every input
label used on the other branch occurs on the reference branch as
well. At each such label the last equality makes the conditional law
of $(D_Y,D_Z)$ the same on both branches. This enforces $W$ on
all used inputs with consistent relabelings of the outputs.
Conversely, using the original labels on both branches satisfies
all three conditions.

Require $S,U,V$ independent and impose the first four equalities
in \eqref{eq:logic-law} with $Q$ omitted. These are exactly the
remaining factorizations in \eqref{eq:law}. Theorem~\ref{thm:main}
now gives the stated projection.

In addition to the 14 variables in $T$, the reference law uses
$m+3$ variables. The two uniform pads use six, the selector one,
the conditional uniform triples twelve, and the selected coordinates
six. The two cardinality tests for $C$ and $D_X$ use four each.
Thus $d=m+50=3\lceil\log_2 N\rceil+50$.
\end{IEEEproof}

The resulting number of entropy coordinates satisfies
$2^d-1<2^{53}N^3$. Theorem~\ref{thm:cone} uses the entropic region itself. Replacing it
by the closed almost-entropic cone before imposing the equalities would
require a separate stability argument. A bound on the number of entropy
coordinates leaves the alphabet sizes of the realizing variables open.

\section{Discussion}\label{sec:discussion}
The proof of Theorem~\ref{thm:main} rests on two observations.
Delaying transmission by one block puts all the observations
needed to decode a message symbol in its future. In the other
direction, stationarity allows us to dispense with the terminal
variables at a cost of at most $I(S;A)$ and $I(S;B)$ bits,
respectively, over the entire block.

Given $W$ and $\epsilon>0$, how large must $s$ be for $\C_s$ to
approximate $\C(W)$ to within $\epsilon$ in each coordinate?
For rational $W$, an effective upper bound on $s$ would give an
approximation algorithm by Section~\ref{sec:eval}. For the
Blackwell channel, an error of at most $\epsilon$ per coordinate
costs at most $3\epsilon$ in $2R_1+R_2$. Theorem~\ref{thm:gap}
therefore requires
\[
 \log s\ge \frac{1}{16\sqrt{3\epsilon}}-3.
\]

For the stationary extension of Marton's inner bound in
Proposition~\ref{prop:marton}, fix $s=|\Sset|$ and recall that
$k=|\X|$. In the next version we plan to show that $ks$ letters
suffice for each of $U$ and $V$ and $s(ks-1)+4$ for $C$, regardless
of the alphabet sizes of $A$ and $B$. The key is to preserve the
joint law of $(S,X,S')$ when reducing the support of $C$.
Can the cardinalities of $S,A,B$ themselves be bounded in terms
of the channel alphabets alone? For the Blackwell channel, constant
$S,A,B$ already suffice in this formula.

Theorem~\ref{thm:logic} leaves open whether membership in the
closed capacity region can be expressed by a purely universal
formula in Li's linear entropy hierarchy.

The argument of Theorem~\ref{thm:main} extends to any fixed number
of receivers with private messages. The proof uses a joint terminal
distribution, one backward recursion per receiver, and a union
bound over the decoding errors.

We sketch the extension to the two-user discrete memoryless
interference channel with independent private messages and no
feedback. We plan to give a full treatment in a separate paper.
The proposed capacity region is again the closure of the set of
nonnegative rate pairs satisfying \eqref{eq:capacity} under
\eqref{eq:law} and \eqref{eq:stationarity}, with the following
change. In \eqref{eq:law} put $X=(X_1,X_2)$ and
$S=(S^{(1)},S^{(2)})$ and replace the encoder kernel by
\[
 E_1(x_1,s^{(1)\prime}\mid s^{(1)},u)\,E_2(x_2,s^{(2)\prime}\mid s^{(2)},v).
\]
In the converse we take $k=|\X_1||\X_2|$. Each encoder keeps the
position in the block, its own codeword, and its own message prefix.
The common position explains why the two components of $S$ may be
dependent. For achievability we draw a fresh initial pair for each
block. Averaging fixes the entire sequence of pairs, both codebooks,
and the random seeds of both encoders once for all message pairs.
Each encoder then uses only its own message.

\section*{Formal Verification and Acknowledgments}
\begingroup\small
Formal versions of all ten numbered results in this paper were
verified in Lean~4.37.0-rc1. The proofs contain no placeholders
and depend only on propositional extensionality, quotient soundness,
and the axiom of choice. The exported proof terms were also
checked independently by Nanoda and Lean4Lean. Some of the formal
proofs differ from those given here.

The authors used OpenAI's ChatGPT to explore mathematical
ideas, develop proof strategies, and generate candidate proofs for
the results in Sections~\ref{sec:main}--\ref{sec:cone}. It was also used to develop the Lean formalization and to draft the manuscript. The authors have independently
examined the mathematical arguments and take full responsibility
for the contents of this paper.
\endgroup

\ifdim\pagetotal>.45\textheight\clearpage\fi

\end{document}